\documentclass[aps,pra,twocolumn,nofootinbib]{revtex4-2}

\usepackage{amsmath}
\usepackage{amssymb}
\usepackage{amsthm}
\usepackage{braket}
\usepackage{graphicx}
\usepackage{physics}
\usepackage{bm}
\usepackage[colorlinks=true,linkcolor=blue,citecolor=blue,urlcolor=blue]{hyperref}
\usepackage{float}

\newtheorem{theorem}{Theorem}

\newtheorem{lemma}{Lemma}
\newtheorem{proposition}{Proposition}

\begin{document}

\title{Hidden information in indivisible stochastic processes: a bound on indivisibility and a limit on redundant exposure}

\author{Eilon Poem-Kalogerakis}
\email{eilon.poem@gmail.com}
\thanks{ORCID: \href{https://orcid.org/0000-0001-9387-9234}{0000-0001-9387-9234}}

\date{\today}

\begin{abstract}
The indivisible stochastic interpretation of quantum mechanics treats quantum
systems as stochastic systems with a single definite configuration at all
times. Quantum effects arise from \emph{indivisible} periods, over which the
transition probabilities cannot be composed from those of shorter intervals.
The wave function is then viewed as a tool for calculating transition probabilities across
such periods. We show that the information specifying the configuration of the
system at a given time splits into a part registered by the environment, a
part visible in the transition probabilities, and a hidden part. We prove
that indivisibility is bounded by the hidden part, for
each initial configuration, on average, and for the marginal transition
probabilities. The hidden information obeys an exact balance: it is
generated by the configuration-mixing terms of the Hamiltonian and registered
by the environment, at a rate that grows with the number of local environments to
which each hidden bit is exposed. This number exceeds one only when the
hidden information is correlated across the constituents of the system. It is
limited by the ratio of the configuration-mixing rate to the registration
rate, whereas the number of independently evolving constituents is not
limited. A quantum computer without error
correction is subject to the same limit. Error correction removes it by
exporting the registered entropy, at a thermodynamic cost that is extensive
but negligible in practice.
\end{abstract}

\maketitle

\section{Introduction}
\label{sec:introduction}

The indivisible stochastic interpretation of quantum mechanics, pioneered by
Barandes~\cite{barandes2025,barandes2025indiv,barandes2024arxiv}, restricts
physical reality (ontology, what exists) to configurations of particles or
fields with definite attributes at all times, without sacrificing the empirical
success of quantum theory. Its central feature is that the stochastic dynamics
can be \emph{indivisible}: over some intervals the transition matrix cannot be
decomposed into a sequence of concatenated stochastic processes. Such periods
generate quantum interference and entanglement, and the wave function serves
only as a tool to compute transition probabilities across them.

This framework has been recently extended to arbitrary quantum
channels~\cite{doukas2026}, the Hilbert-space formalism has been described as a
Markovian embedding of an indivisible process~\cite{barandes2026deflationary},
and further results include a generalized Born rule~\cite{barandes2026born},
the Tsirelson bound~\cite{barandes2026chsh}, and a geometric characterization
of two-configuration dynamics~\cite{pimenta2025}. In particular, division
events, the points where the process is divisible, have been associated
with environments that record the
configuration~\cite{barandes2025,calvo2027,doukas2026}. Still missing,
however, is a physical condition determining when the dynamics can be
indivisible, and thus quantum, or must be divisible, and thus classical.

Here, we identify such a condition: indivisibility is bounded by the amount
of information about the configuration that remains hidden from the
environment. We then follow how the hidden
information is generated by the Hamiltonian and registered by the environment.
The resulting balance limits how many constituents an indivisible process can
correlate, but not how many can evolve indivisibly but independently.

The rest of this manuscript is organized as follows.
Sections~\ref{sect:info_metrics}--\ref{sect:bound_theorems} make the bound
precise: the configuration information splits exactly into a part registered
by the environment, a part visible in the transition probabilities, and a
hidden part; the bound holds for each initial configuration, on average, and
for the marginal transition probabilities; and, as the Ramsey sequence shows,
it is tight for a qubit near the classical limit. Section~\ref{sec:balance}
derives the balance for a system of many sites, each registered by its own
environment. The registration rate is bounded from below by a correlation
number, the number of local environments to which each hidden bit is exposed,
which exceeds one only when the hidden information is correlated across
sites. Since correlations take a time to establish that is bounded by
the Mandelstam-Tamm~\cite{mandelstam1945} and
Lieb-Robinson~\cite{lieb1972,bravyi2006} speed limits, the correlation number is
limited by the ratio of the configuration-mixing rate to the registration
rate. This excludes processes that hide which of several macroscopically
distinct configurations is realized, and recovers, quantitatively, the central
conclusion of decoherence theory~\cite{joos1985,zurek2003}.
Section~\ref{sec:qc} shows that a quantum computer without error correction is
subject to the same limit, and that error correction removes it by exporting
the registered entropy at a negligible Landauer cost. Section~\ref{sec:discussion}
discusses the results, and Sec.~\ref{sec:conclusions} concludes. Proofs and
technical details are given in the Appendices.

\section{Information metrics}
\label{sect:info_metrics}

We start by defining metrics that characterize how much configuration
information a system leaks to its environment during a dynamical process.
Like the wave function, they belong to the physical rules (nomology) rather
than to the physical entities themselves: they are computed from the channel
that describes the process.

Consider a system \mbox{$S$} of dimension \mbox{$d_S$} that interacts with an environment
\mbox{$E$} initialized in a pure state \mbox{$|0\rangle_E$}. By the Stinespring dilation
theorem~\cite{nielsenchuang}, the joint unitary evolution \mbox{$U_{SE}$} over the
interval \mbox{$0\to t$} defines a channel \mbox{$\mathcal{E}_1$} with Kraus operators
\mbox{$K_m={}_E\langle m|U_{SE}|0\rangle_E$}, which satisfy
\mbox{$\sum_mK_m^\dagger K_m=I_S$}. We condition the process on its initial
configuration: the system starts in one of the configuration basis vectors
\mbox{$\{|k\rangle\}_{k=1}^{d_S}$}, and
\mbox{$\sigma_k\equiv\mathcal{E}_1(|k\rangle\langle k|)$} is its density matrix at
time \mbox{$t$}. Under the stochastic-quantum
correspondence~\cite{barandes2025}, which extends to general quantum
channels~\cite{doukas2026}, the diagonal elements of \mbox{$\sigma_k$} are the
transition probabilities between configurations over the interval
\mbox{$0\to t$},
\begin{equation}
\Gamma(t,0)_{jk}\equiv\langle j|\sigma_k|j\rangle=\sum_m|(K_m)_{jk}|^2,
\label{eq:Gamma_t0}
\end{equation}
that is, the probabilities of the configurations \mbox{$j$} at time \mbox{$t$}
given the initial configuration \mbox{$k$}. The off-diagonal elements of
\mbox{$\sigma_k$} carry information that is \emph{hidden} at time \mbox{$t$}:
it does not appear in the configuration probabilities and has not been
registered by the environment, yet it can shape the transition probabilities
over a subsequent interval. All entropies are measured in bits.

\subsection{Registered entropy}

The entropy that the environment acquires when the system starts in
configuration \mbox{$k$} is the von Neumann entropy of the environment density
matrix \mbox{$\rho_{E,k}$}, whose elements are
\begin{equation}
    \left(\rho_{E,k}\right)_{mn} = \sum_{i=1}^{d_S} (K_m)_{ik}(K_n)^*_{ik}.
\end{equation}
Because the system and the environment together remain in a pure state,
their two density matrices have the same nonzero eigenvalues, and
\begin{equation}
S(\rho_{E,k}) = S(\sigma_k).
\label{eq:actual_leakage}
\end{equation}
We call \mbox{$S(\sigma_k)$} the registered entropy: the entropy that the
environment has registered, computed from the system alone. Averaging over the
initial configurations with equal weights gives the average registered entropy
\mbox{$\bar S\equiv d_S^{-1}\sum_kS(\sigma_k)$}.

\subsection{Maximal registered entropy}

The largest entropy that can be registered without changing the
configuration probabilities at time \mbox{$t$} is obtained by adding an
apparatus \mbox{$A$}, initialized in a pure state \mbox{$|0\rangle_A$}, that
records the configuration of the system perfectly at time \mbox{$t$}. The
environment and the apparatus together then hold
\begin{equation}
S_{\max}(\sigma_k) \equiv S\left(\rho_{EA,k}\right) = S(\mathcal{D}_S[\sigma_k]),
\label{eq:max_leakage}
\end{equation}
where the second equality again follows from the purity of the joint state of
\mbox{$S$}, \mbox{$E$} and \mbox{$A$}, and
\[
\mathcal{D}_S[\rho]\equiv\sum_j|j\rangle\langle j|\rho|j\rangle\langle j|
\]
is the complete dephasing map, which removes all off-diagonal elements in the
configuration basis. Explicitly,
\begin{equation}
    \left(\mathcal{D}_S[\sigma_k]\right)_{ij} = \delta_{ij}\,\Gamma(t,0)_{ik},
\end{equation}
so that \mbox{$S_{\max}(\sigma_k)$} is the Shannon entropy of the transition
probabilities \mbox{$\{\Gamma(t,0)_{jk}\}_j$} from the initial configuration
\mbox{$k$}. For a general density matrix \mbox{$\rho$} we write
\mbox{$S_{\max}(\rho)\equiv S(\mathcal{D}_S[\rho])$}.

To describe averages over the initial configurations, let the initial
configuration be a random variable \mbox{$K$}, uniformly distributed over the
\mbox{$d_S$} configurations, and let \mbox{$J$} be the configuration at time
\mbox{$t$}. Their joint distribution is
\mbox{$p(k,j)=\Gamma(t,0)_{jk}/d_S$}, so that the distribution of \mbox{$J$}
given \mbox{$K=k$} is the diagonal of \mbox{$\sigma_k$} and
\mbox{$H(J|K=k)=S_{\max}(\sigma_k)$}. The average maximal registered entropy
is therefore the conditional Shannon entropy of the configuration at time
\mbox{$t$} given the initial one,
\begin{equation}
\bar S_{\max}\equiv\frac{1}{d_S}\sum_{k=1}^{d_S}S_{\max}(\sigma_k)=H(J|K).
\label{eq:Smaxbar}
\end{equation}

\subsection{Configuration-specific and average hidden information}

The hidden information is the configuration information that the environment has
not registered, the amount that a complete record would still add. For a
density matrix \mbox{$\rho$} of the system, it is defined as the Umegaki relative
entropy~\cite{umegaki1962} between \mbox{$\rho$} and its dephased counterpart,
which reduces to the difference between the maximal and the registered
entropy~\cite{hiai1981,baumgratz2014}
(Appendix~\ref{appendix:Umegaki-to-von-Neumann}),
\begin{equation}
L(\rho) \equiv D\left(\rho \,\parallel\, \mathcal{D}_S[\rho]\right)
=S_{\max}(\rho) - S(\rho).
\label{eq:path_leakage_gap}
\end{equation}
For the initial configuration \mbox{$k$}, the configuration-specific hidden
information is \mbox{$L(\sigma_k)$}. It satisfies
\mbox{$0\leq L(\sigma_k)\leq\log_2d_S$}, and it vanishes if and only if
\mbox{$\sigma_k$} is diagonal, that is, if no configuration information is
hidden. It is the relative entropy of coherence of \mbox{$\sigma_k$} in the
configuration basis~\cite{baumgratz2014}.

Averaging over the initial configurations, with equal weights, defines the
average hidden information of the process,
\begin{equation}\label{eq:C_quantum_def}
\bar L \equiv \frac{1}{d_S}\sum_{k=1}^{d_S} L(\sigma_k),
\end{equation}
the average amount of configuration information that the process keeps
hidden from the environment. Averaging
\mbox{$S_{\max}(\sigma_k)=S(\sigma_k)+L(\sigma_k)$},
Eq.~(\ref{eq:path_leakage_gap}), in the same way gives
\begin{equation}
\bar S_{\max}=\bar S+\bar L.
\label{eq:Smax_split}
\end{equation}

\subsection{Marginal hidden information}
\label{sec:marginal_hidden}

The two quantities above resolve the process by its initial configuration.
If the initial configuration is not resolved, and is uniformly distributed
as in Eq.~(\ref{eq:C_quantum_def}), the system at time \mbox{$t$} is described
by the marginal density matrix
\begin{equation}
\bar\sigma\equiv\frac{1}{d_S}\sum_{k=1}^{d_S}\sigma_k
=\mathcal{E}_1\!\left(\frac{I}{d_S}\right),
\label{eq:sigmabar}
\end{equation}
Since \mbox{$\mathcal{D}_S$} is linear, the diagonal of \mbox{$\bar\sigma$} is
the distribution of \mbox{$J$}, and its maximal registered entropy is the
total configuration information at time \mbox{$t$},
\begin{equation}
S_{\max}(\bar\sigma)=H(J).
\label{eq:Smax_marginal}
\end{equation}
The configuration information that remains hidden is the marginal hidden
information \mbox{$L(\bar\sigma)$}, Eq.~(\ref{eq:path_leakage_gap}). Since
\mbox{$\mathcal{D}_S$} is linear and the relative entropy is jointly
convex~\cite{nielsenchuang},
\begin{equation}
L(\bar\sigma)\leq\bar L:
\label{eq:marginal_leq_average}
\end{equation}
leaving the initial configuration unresolved can only reduce the hidden
information. The difference is identified in Sec.~\ref{sec:decomposition}.

\subsection{Decomposition of the configuration information}
\label{sec:decomposition}

For a single initial configuration, the configuration information that a
complete record would hold splits into a registered and a hidden part, and
Eq.~(\ref{eq:Smax_split}) states the same for their averages. When the initial
configuration is not known, a third part appears. The total configuration
information, Eq.~(\ref{eq:Smax_marginal}), exceeds the average maximal
registered entropy, Eq.~(\ref{eq:Smaxbar}), by the mutual information
\mbox{$I(K;J)$} between the initial configuration and the configuration at time
\mbox{$t$}: by the chain rule \mbox{$H(J)=H(J|K)+I(K;J)$}, Eq.~\eqref{eq:Smaxbar}, and
Eq.~(\ref{eq:Smax_split}),
\begin{equation}
H(J)=\bar S_{\max}+I(K;J)=\bar S+\bar L+I(K;J).
\label{eq:decomposition}
\end{equation}
All three terms on the right-hand side are non-negative. The
average registered entropy \mbox{$\bar{S}$} is the part already held by the environment. The
\emph{visible information} \mbox{$I(K;J)$} is the part that can be inferred
from the initial configuration through the transition probabilities; it is a
function of configuration statistics alone. The average hidden information \mbox{$\bar{L}$} is the
remainder, the information that only the off-diagonal elements of the
\mbox{$\sigma_k$} carry. As we show in Sec.~\ref{sect:bound_theorems}, only
this last part can support indivisible dynamics. For a single, known initial
configuration the visible term is absent, and Eq.~(\ref{eq:decomposition})
reduces to Eq.~(\ref{eq:Smax_split}).

\begin{figure}[t]
\includegraphics[width=\columnwidth]{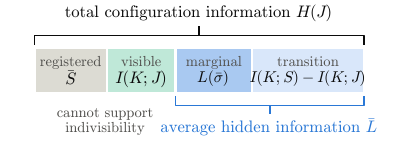}
\caption{Decomposition of the total configuration information,
Eq.~(\ref{eq:decomposition}), with the average hidden information split into
its marginal and transition parts, Eq.~(\ref{eq:Cq_split}). The registered
entropy and the visible information cannot support indivisibility
(Sec.~\ref{sect:bound_theorems}). Segment widths are illustrative.}
\label{fig:measures}
\end{figure}

The same variables identify the difference between the average and the
marginal hidden information, Eq.~(\ref{eq:marginal_leq_average}). The
average hidden information splits into hidden information about the current
configuration and hidden information about the transition that led to it,
\begin{equation}
\bar L=L(\bar\sigma)+\left[I(K;S)-I(K;J)\right],
\label{eq:Cq_split}
\end{equation}
where \mbox{$I(K;S)\equiv S(\bar\sigma)-\bar S$} is the Holevo information that
the system holds about the initial configuration, and
\mbox{$I(K;J)=S_{\max}(\bar\sigma)-\bar S_{\max}$} is the Holevo information
of the dephased ensemble \mbox{$\{\mathcal{D}_S[\sigma_k]\}$}, the part that
survives a complete registration of the configuration. The first term is the
marginal hidden information of Sec.~\ref{sec:marginal_hidden}. The second,
the \emph{transition} hidden information, is non-negative
(Appendix~\ref{app:decomposition}); it is the information about the initial
configuration that is carried by the off-diagonal elements and is lost when
the configuration is registered. It has the form of a quantum discord
evaluated in the configuration basis~\cite{ollivier2001,henderson2001}.
The roles of the two parts in indivisible dynamics are discussed in
Sec.~\ref{sec:ramsey}. The decomposition and this split are summarized in
Fig.~\ref{fig:measures}.

The hidden information \mbox{$\bar{L}$} accounts for all of the off-diagonal structure,
measured relative to the configuration probabilities, whether or not it later
affects the transition probabilities. It therefore measures what the
off-diagonal elements can contribute to later transition probabilities, not
what they do contribute: that depends on the subsequent evolution, which
must convert the off-diagonal elements into differences between
configuration probabilities~\cite{doukas2026}.

\section{Dynamical indivisibility}
\label{sect:indiv_metrics}

We now define metrics for the footprint that indivisible dynamics leaves on
the transition probabilities between configurations. Let the system evolve
over two consecutive intervals, \mbox{$0\to t$} (\mbox{$\mathcal{E}_1$}) and \mbox{$t\to t'$}
(\mbox{$\mathcal{E}_2$}). In addition to the transition probabilities
\mbox{$\Gamma(t,0)$} of the first interval, Eq.~(\ref{eq:Gamma_t0}), the
stochastic-quantum correspondence gives the transition probabilities over
the second interval and over the whole process,
\begin{equation}
\begin{aligned}
\Gamma(t',t)_{ij}&=\langle i|\mathcal{E}_2\big[|j\rangle\langle j|\big]|i\rangle,\\
\Gamma(t',0)_{ik}&=\langle i|\mathcal{E}_2[\sigma_k]|i\rangle .
\end{aligned}
\label{eq:Gammas}
\end{equation}
The process is divisible at the intermediate time \mbox{$t$} if the transition
matrix of the whole process is the composition of those of the two
intervals, as the Chapman-Kolmogorov law requires,
\begin{equation}
\Gamma(t', 0)=\Gamma_{\text{div}}(t', 0)\equiv\Gamma(t', t)\,\Gamma(t, 0),
\label{eq:chapman}
\end{equation}
and indivisible otherwise. This notion of divisibility refers to the
physical continuation: \mbox{$\Gamma(t',t)$} is the transition matrix that
\mbox{$\mathcal{E}_2$} assigns to sharp configurations at time \mbox{$t$}. It implies,
but is not implied by, the weaker property that some stochastic matrix \mbox{$K$}
satisfies \mbox{$\Gamma(t',0)=K\,\Gamma(t,0)$}. The weaker property is equivalent
to a monotonic decrease of information~\cite{buscemi2016}, has been
characterized geometrically for two configurations~\cite{pimenta2025}, and
is ruled out by any revival of the distinguishability of configuration
distributions~\cite{doukas2026}. For multi-time statistics, the classicality
of a quantum process in a fixed basis has been related to the generation and
detection of coherence in that basis~\cite{smirne2019,milz2020}.

By Eqs.~(\ref{eq:Gamma_t0}) and (\ref{eq:Gammas}),
\mbox{$\Gamma_{\rm div}(t',0)_{ik}=\langle i|\mathcal{E}_2[\mathcal{D}_S[\sigma_k]]|i\rangle$}:
the divisible process is the one in which the configuration is completely
registered at time \mbox{$t$}, a division event in the sense of
Ref.~\cite{barandes2025}. The actual and the divisible processes thus differ
only through the off-diagonal elements of \mbox{$\sigma_k$}, which carry predictive
information that the configuration distribution at time \mbox{$t$} does not
contain~\cite{doukas2026}.

In contrast to the information metrics of
Sec.~\ref{sect:info_metrics}, which require knowledge of the entire \mbox{$\sigma_k$}, the indivisibility
metrics defined below `see' the off-diagonal elements of \mbox{$\sigma_k$} only through their effect on
transition probabilities. Those can be estimated from configuration
statistics alone: \mbox{$\Gamma(t',0)$} by observing the configuration at \mbox{$t'$}
only, and \mbox{$\Gamma_{\rm div}(t',0)$} by observing it also at \mbox{$t$}, since an
observation at \mbox{$t$} is a complete registration. The indivisibility metrics are therefore functions of configuration statistics alone.

\subsection{Configuration-specific and average indivisibility}

We define the configuration-specific indivisibility for an initial
configuration \mbox{$k$} as the normalized total-variation distance between the actual
and the divisible distributions of final configurations,
\begin{equation}
\delta(\sigma_k) \equiv \left(\frac{d_S}{d_S - 1}\right) \cdot \frac{1}{2} \sum_{i=1}^{d_S} \left| (\Gamma(t', 0))_{ik} - (\Gamma_{\text{div}}(t', 0))_{ik} \right|.
\label{eq:delta_k_def}
\end{equation}
By Eqs.~(\ref{eq:Gamma_t0}), (\ref{eq:Gammas}) and (\ref{eq:chapman}), the
actual and the divisible distributions of final configurations are the
diagonals of \mbox{$\mathcal{E}_2[\sigma_k]$} and
\mbox{$\mathcal{E}_2[\mathcal{D}_S[\sigma_k]]$}. For a general density matrix
\mbox{$\rho$} we therefore define
\begin{equation}
\delta(\rho)\equiv\left(\frac{d_S}{d_S-1}\right)\frac12\sum_{i=1}^{d_S}
\big|\langle i|\mathcal{E}_2\big[\rho-\mathcal{D}_S[\rho]\big]|i\rangle\big|,
\label{eq:delta_rho}
\end{equation}
which depends on the second interval through \mbox{$\mathcal{E}_2$} and reduces
to Eq.~(\ref{eq:delta_k_def}) for \mbox{$\rho=\sigma_k$}. The normalization makes the largest possible value equal to one for every
\mbox{$d_S$}, as shown in Appendix~\ref{app:probabilistic_proof}. 
In the picture of Appendix~\ref{app:probabilistic_proof}, in which the
environment either registers the configuration completely at time \mbox{$t$} or
not at all, \mbox{$\delta(\sigma_k)$} is a lower bound on the probability that no
division event has occurred by time \mbox{$t$} when the initial configuration was \mbox{$k$}.
\begin{figure}[t]
\includegraphics[width=\columnwidth]{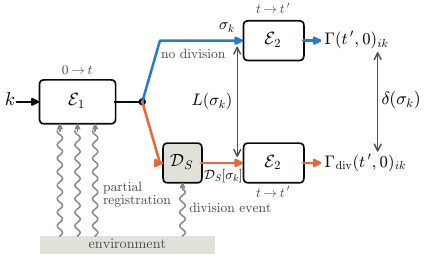}
\caption{The two-interval process. From the initial configuration \mbox{$k$}, the
channel \mbox{$\mathcal{E}_1$} produces the density matrix \mbox{$\sigma_k$} at time \mbox{$t$};
during this interval the environment partially registers the configuration.
In the actual process (upper path), \mbox{$\mathcal{E}_2$} acts on \mbox{$\sigma_k$} and
yields the transition probabilities \mbox{$\Gamma(t',0)_{ik}$}. In the divisible
process (lower path), a division event at \mbox{$t$}, a complete registration of the
configuration, replaces \mbox{$\sigma_k$} by \mbox{$\mathcal{D}_S[\sigma_k]$} and yields
\mbox{$\Gamma_{\rm div}(t',0)_{ik}$}. The hidden information \mbox{$L(\sigma_k)$} compares the
two density matrices at \mbox{$t$}, the indivisibility \mbox{$\delta(\sigma_k)$} compares the two
output distributions at \mbox{$t'$}, and Theorem~\ref{theorem:bound}
bounds the second by the first.}
\label{fig:scheme}
\end{figure}

Figure~\ref{fig:scheme} summarizes the construction: the indivisibility
compares the actual process with one in which a division event occurs at
the intermediate time \mbox{$t$}.

Averaging over the initial configurations, with the same equal weights as in
Eq.~(\ref{eq:C_quantum_def}), defines the average indivisibility,
\begin{equation}
\begin{split}
&\bar\delta \equiv \frac{1}{d_S} \sum_{k=1}^{d_S} \delta(\sigma_k)\\=&\frac{1}{2(d_S-1)} \sum_{i,k=1}^{d_S} \left| (\Gamma(t', 0))_{ik} - (\Gamma_{\text{div}}(t', 0))_{ik} \right|.
\label{eq:Delta_global_def}
\end{split}
\end{equation}

\subsection{Marginal indivisibility}

The two metrics above resolve the transition probabilities by the initial
configuration. If the initial configuration is not resolved, and is
uniformly distributed as in Eq.~(\ref{eq:C_quantum_def}), only the
transition probabilities averaged over it are accessible. Their departure
from divisibility defines the marginal indivisibility,
\begin{equation}
\begin{aligned}
\delta(\bar\sigma)\equiv\frac{1}{2(d_S-1)}\sum_{i=1}^{d_S}
\Bigg|\sum_{k=1}^{d_S}\Big[(\Gamma(t',0))_{ik}
-(\Gamma_{\rm div}(t',0))_{ik}\Big]\Bigg|.
\end{aligned}
\label{eq:deltabar}
\end{equation}
By the linearity of \mbox{$\mathcal{E}_2$} and \mbox{$\mathcal{D}_S$}, this is
Eq.~(\ref{eq:delta_rho}) for the density matrix
\mbox{$\bar\sigma$} of Eq.~(\ref{eq:sigmabar}),
as the notation indicates. By the triangle inequality,
\mbox{$\delta(\bar\sigma)\leq\bar\delta$}: averaging
over the initial configuration can hide indivisibility that the resolved
transition probabilities reveal.

\section{Hidden information bounds indivisibility}\label{sect:bound_theorems}
\subsection{Bound theorem}

We now prove the first main result of this work: the indivisibility is
bounded from above by the hidden information, for each initial
configuration, on average, and for the marginal transition probabilities.

\begin{theorem}[Indivisibility bound]\label{theorem:bound}
Let \mbox{$\kappa \equiv \ln 2/2$}. For every density matrix \mbox{$\rho$} of the
system and every second interval \mbox{$\mathcal{E}_2$},
\begin{equation}\label{eq:theorem_rho}
\delta(\rho)^2 \le \kappa\left(\frac{d_S}{d_S-1}\right)^2L(\rho).
\end{equation}
In particular:
(a)~for every initial configuration \mbox{$k$}, the indivisibility is bounded
by the hidden information,
\begin{equation}\label{eq:theorem2_path}
\delta(\sigma_k)^2 \le  \kappa\left(\frac{d_S}{d_S-1}\right)^2L(\sigma_k);
\end{equation}
(b)~the average indivisibility is bounded by the average hidden information,
\begin{equation}\label{eq:theorem1_avg}
\bar\delta^2 \le \kappa \left(\frac{d_S}{d_S-1}\right)^2\bar L;
\end{equation}
(c)~the marginal indivisibility is bounded by the marginal hidden
information,
\begin{equation}
\delta(\bar\sigma)^2\leq\kappa\left(\frac{d_S}{d_S-1}\right)^2
L(\bar\sigma).
\label{eq:marginal_bound}
\end{equation}
\end{theorem}

\begin{proof}
The total-variation distance between the diagonals of two density matrices
does not exceed their trace distance~\cite{nielsenchuang}, with
\mbox{$\Vert A \Vert_1 \equiv \text{Tr}\sqrt{A^\dagger A}$}, so that by
Eq.~(\ref{eq:delta_rho})
\begin{equation}\label{eq:expanded_trace_bound}
\delta(\rho) \le \left(\frac{d_S}{d_S-1}\right)\frac{1}{2}\Vert \mathcal{E}_2[\rho] - \mathcal{E}_2[\mathcal{D}_S[\rho]] \Vert_1.
\end{equation}
Because \mbox{$\mathcal{E}_2$} is completely positive and trace preserving, it does
not increase the trace distance~\cite{nielsenchuang},
\begin{equation}\label{eq:expanded_dpi_step}
\Vert \mathcal{E}_2[\rho] - \mathcal{E}_2[\mathcal{D}_S[\rho]] \Vert_1 \le \Vert \rho - \mathcal{D}_S[\rho] \Vert_1.
\end{equation}
Combining the two inequalities,
\begin{equation}\label{eq:expanded_combined_intermediate}
\delta(\rho) \le \left(\frac{d_S}{d_S-1}\right)\frac{1}{2}\Vert \rho - \mathcal{D}_S[\rho] \Vert_1.
\end{equation}
Pinsker's inequality~\cite{pinsker1964} bounds the trace distance by the
Umegaki relative entropy,
\[
D(\rho_1 \parallel \rho_2) \equiv \text{Tr}(\rho_1 \log_2 \rho_1) - \text{Tr}(\rho_1 \log_2 \rho_2);
\]
with logarithms to base two it reads
\begin{equation}\label{eq:expanded_pinsker_step}
\Vert \rho - \mathcal{D}_S[\rho] \Vert_1 \le \sqrt{2 \ln 2 \cdot D\left(\rho \;\Big\Vert\; \mathcal{D}_S[\rho]\right)}.
\end{equation}
Substituting Eq.~(\ref{eq:expanded_pinsker_step}) into
Eq.~(\ref{eq:expanded_combined_intermediate}), squaring, and using
Eq.~(\ref{eq:path_leakage_gap}) gives Eq.~(\ref{eq:theorem_rho}).

Parts (a) and (c) are Eq.~(\ref{eq:theorem_rho}) for \mbox{$\rho=\sigma_k$}
and \mbox{$\rho=\bar\sigma$}. For part (b), part (a), the definition of
\mbox{$\bar\delta$}, Eq.~(\ref{eq:Delta_global_def}), and Jensen's inequality for
the concave square root give
\begin{equation}
\begin{split}
\bar\delta \le \left(\frac{d_S}{d_S-1}\right)\frac{1}{d_S}\sum_{k=1}^{d_S} \sqrt{\kappa L(\sigma_k)} \\\le \left(\frac{d_S}{d_S-1}\right)\sqrt{\kappa \cdot \frac{1}{d_S}\sum_{k=1}^{d_S} L(\sigma_k)},
\end{split}
\end{equation}
and squaring with Eq.~(\ref{eq:C_quantum_def}) gives
Eq.~(\ref{eq:theorem1_avg}).
\end{proof}

\subsection{Which information supports indivisibility}
\label{sec:ramsey}

To see which parts of the configuration information can support
indivisibility, at each of the three levels of Theorem~\ref{theorem:bound},
we evaluate both sides of the bound for two generalized Ramsey sequences on a
\mbox{$d_S$}-level system. Let \mbox{$U$} be a unitary that takes every
configuration to a uniform distribution over all configurations,
\mbox{$|\langle j|U|k\rangle|^{2}=1/d_S$} (a Hadamard gate for \mbox{$d_S=2$}, a
discrete Fourier transform in general), let
\mbox{$|\psi_k\rangle\equiv U|k\rangle$}, and let
\begin{equation}
\Lambda_p[\rho]\equiv(1-p)\,\rho+p\,\mathcal{D}_S[\rho]
\label{eq:Lambdap}
\end{equation}
be a partial dephasing channel, in which the environment registers the
configuration with probability \mbox{$p$}. For registration at a constant rate
\mbox{$\gamma$}, \mbox{$p=1-e^{-\gamma t}$}. In the \emph{Ramsey sequence},
\mbox{$\mathcal{E}_1=\Lambda_p\circ U$}, which takes the initial configuration
\mbox{$k$} to \mbox{$|\psi_k\rangle$} before registration. The \emph{reset
sequence} is the Ramsey sequence preceded by a complete population transfer to
configuration \mbox{$0$},
\mbox{$\mathcal{E}_1=\Lambda_p\circ U\circ\mathcal{R}_0$}, where
\mbox{$\mathcal{R}_0$} takes every density matrix to \mbox{$|0\rangle\langle0|$},
so that \mbox{$U\circ\mathcal{R}_0$} takes every initial configuration to the same wave function
\mbox{$|\psi_0\rangle$}. In both sequences
\mbox{$\mathcal{E}_2=U^{\dagger}$}, and the two differ only in whether the
wave function at time \mbox{$t$} depends on the initial configuration or not.

\emph{Configuration-specific and average levels.} The intermediate density
matrices are
\begin{equation}
\sigma_k=(1-p)\,|\psi_{k'}\rangle\langle\psi_{k'}|+p\,\frac{I}{d_S},
\label{eq:sigma_ramsey}
\end{equation}
with \mbox{$k'=k$} in the Ramsey sequence and \mbox{$k'=0$} in the reset
sequence, and \mbox{$\mathcal{D}_S[\sigma_k]=I/d_S$} in both. The divisible
transition probabilities are therefore uniform,
\mbox{$(\Gamma_{\rm div})_{ik}=1/d_S$}, while the actual ones are
\begin{equation}
\Gamma(t',0)_{ik}=(1-p)\,\delta_{ik'}+\frac{p}{d_S}.
\label{eq:Gamma_ramsey}
\end{equation}
Inserting these into Eq.~(\ref{eq:delta_k_def}) gives, in both sequences and
for every \mbox{$k$} and every \mbox{$d_S$},
\begin{equation}
\delta(\sigma_k)=\bar\delta=1-p .
\label{eq:Delta_ramsey}
\end{equation}
The indivisibility equals the probability that the configuration has not
been registered. In both sequences \mbox{$\sigma_k$} has the eigenvalues
\[
\frac{d_S-(d_S-1)p}{d_S}\ \ (\text{once}),\qquad
\frac{p}{d_S}\ \ (d_S-1\ \text{times}),
\]
and \mbox{$S_{\max}(\sigma_k)=\log_2 d_S$}. The hidden information is
therefore the same for every \mbox{$k$} and in both sequences,
\begin{equation}
\begin{aligned}
\bar L(p)=\log_2 d_S
&+\frac{d_S-(d_S-1)p}{d_S}\,\log_2\frac{d_S-(d_S-1)p}{d_S}\\
&+(d_S-1)\,\frac{p}{d_S}\,\log_2\frac{p}{d_S},
\end{aligned}
\label{eq:Cq_ramsey}
\end{equation}
which reduces to \mbox{$\bar L(p)=1-H_2(p/2)$} for a qubit, with \mbox{$H_2$} the
binary entropy. At these two levels the sequences are identical, and parts
(a) and (b) of Theorem~\ref{theorem:bound} coincide.

\emph{Marginal level.} The sequences differ in the marginal density matrix,
Eq.~(\ref{eq:sigmabar}). In the Ramsey sequence
\mbox{$\sum_k|\psi_k\rangle\langle\psi_k|=UU^\dagger=I$}, so that
\mbox{$\bar\sigma=I/d_S$} for every \mbox{$p$}. Then \mbox{$L(\bar\sigma)=0$} and
\mbox{$\delta(\bar\sigma)=0$}, and part (c) holds trivially. In the reset
sequence \mbox{$\bar\sigma=\sigma_k$}, so that \mbox{$L(\bar\sigma)=\bar L(p)$} and
\mbox{$\delta(\bar\sigma)=1-p$}. In terms of Eq.~(\ref{eq:Cq_split}), neither
sequence carries visible information, since \mbox{$\Gamma(t,0)$} is uniform and
\mbox{$I(K;J)=0$}. In the Ramsey sequence all the hidden information is
transition hidden information, \mbox{$I(K;S)=\log_2d_S-S(\sigma_k)=\bar L(p)$},
and it produces indivisibility only in the transition probabilities resolved
by the initial configuration. In the reset sequence all of it is marginal
hidden information, \mbox{$I(K;S)=0$}, and the indivisibility appears equally
in the marginal transition probabilities. Either part of the hidden
information can thus support complete indivisibility on its own, as both
sequences show at \mbox{$p=0$}.

The opposite extreme is population decay of a qubit with decay probability
\mbox{$\eta$},
\[
\sigma_0=|0\rangle\langle0|,\qquad
\sigma_1=\eta\,|0\rangle\langle0|+(1-\eta)\,|1\rangle\langle1| .
\]
Both
density matrices are diagonal, so that \mbox{$L(\sigma_k)=0$} and, by
Theorem~\ref{theorem:bound}, \mbox{$\delta(\sigma_k)=0$} for every
\mbox{$\mathcal{E}_2$}, although the configuration changes and the environment
registers the decay, \mbox{$\bar S=\tfrac12H_2(\eta)$}, and the transition
probabilities carry the visible information
\mbox{$I(K;J)=H_2\big(\tfrac{1+\eta}{2}\big)-\tfrac12H_2(\eta)$}. Neither the
registered entropy nor the visible information can support indivisibility.

\subsection{Tightness of the bound}
\label{sec:tightness}

We measure the tightness of Theorem~\ref{theorem:bound} by the ratio of its
two sides for the sequences of Sec.~\ref{sec:ramsey},
\begin{equation}
\mathcal{R}(p)\equiv\kappa\left(\frac{d_S}{d_S-1}\right)^{2}
\frac{\bar L(p)}{(1-p)^{2}}\;\geq\;1 ,
\label{eq:ratio}
\end{equation}
which by Eqs.~(\ref{eq:Delta_ramsey}) and (\ref{eq:Cq_ramsey}) is the same
for parts (a) and (b) in both sequences and for part (c) in the reset
sequence. Its two limits are
\begin{equation}
\begin{split}
&\mathcal{R}(0)=\kappa\left(\frac{d_S}{d_S-1}\right)^{2}\log_2 d_S,
\\
&\lim_{p\to1}\mathcal{R}(p)=\frac{d_S^{2}}{4\,(d_S-1)} ,
\end{split}
\label{eq:ratio_limits}
\end{equation}
where the second follows from the expansion
\[
\bar L(p)\simeq\frac{(d_S-1)(1-p)^{2}}{2\ln2}\qquad(p\to1).
\]

\begin{figure}[t]
\includegraphics[width=\columnwidth]{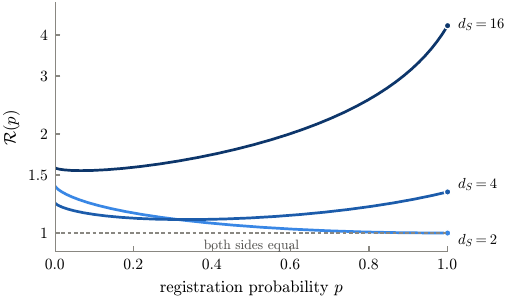}
\caption{Tightness of Theorem~\ref{theorem:bound} for the two Ramsey sequences
of Sec.~\ref{sec:ramsey}: the ratio \mbox{$\mathcal{R}(p)$}, Eq.~(\ref{eq:ratio}),
of the two sides of parts (a) and (b) in both sequences and of part (c) in
the reset sequence, as a function of the registration probability \mbox{$p$},
for \mbox{$d_S=2$}, \mbox{$4$} and \mbox{$16$}. Dots mark the limits of
Eq.~(\ref{eq:ratio_limits}) at \mbox{$p\to1$}; the dashed line marks equality.}
\label{fig:tightness}
\end{figure}

Figure~\ref{fig:tightness} shows \mbox{$\mathcal{R}(p)$} for three values of the system's dimension.
For a qubit, \mbox{$\mathcal{R}$} decreases monotonically from \mbox{$2\ln2\simeq1.39$} at
\mbox{$p=0$} to \mbox{$1$} at \mbox{$p=1$}. The two sides of the bound therefore
never differ by more than \mbox{$39\%$}, and the bound is saturated in the
near-classical limit, where almost all configuration information has been
registered. For larger \mbox{$d_S$} the gap grows with the
dimension in both limits: as \mbox{$\tfrac{1}{2}\ln d_S$} for an isolated system and
as \mbox{$d_S/4$} near the classical limit.

The origin of the gap can be traced through the proof of
Theorem~\ref{theorem:bound}. In both sequences
\mbox{$\mathcal{E}_2[\sigma_k-\mathcal{D}_S[\sigma_k]]$} is diagonal and
\[
\tfrac{1}{2}\|\sigma_k-\mathcal{D}_S[\sigma_k]\|_1=(1-p)\,\frac{d_S-1}{d_S},
\]
so the first two steps of the proof, Eqs.~(\ref{eq:expanded_trace_bound}) and
(\ref{eq:expanded_dpi_step}), hold with equality. The entire gap comes from Pinsker's
inequality, Eq.~(\ref{eq:expanded_pinsker_step}): the hidden information grows with the
logarithm of the number of configurations among which the realized one is
hidden, whereas the indivisibility cannot
exceed one (Appendix~\ref{app:probabilistic_proof}).

Theorem~\ref{theorem:bound} shows that indivisible dynamics
is allowed only when enough configuration information is hidden, and the
Ramsey sequences show that the bound is tight for a qubit and becomes looser
as the dimension grows. Quantum effects can thus be seen as consequences of the
dynamical behavior of a system whose configuration information is hidden
from its environment. How that information is hidden and registered in a
system of many sites is the subject of
Sec.~\ref{sec:balance}.

\section{Dynamical balance of configuration information}
\label{sec:balance}

Theorem~\ref{theorem:bound} is kinematic. It bounds the
indivisibility that a given amount of hidden information can support, but
it does not say how that information is hidden or registered. In this section we
follow the hidden information in time. We show that it obeys an exact balance between
a \emph{hiding} rate, set by the configuration-mixing (transverse) terms of the
system Hamiltonian, and a \emph{registration} rate, set by the
system-environment coupling. The balance limits the number of sites at which each hidden bit of an
indivisible process can be exposed to the environment. It places no size limit on
processes that are divisible and/or uncorrelated.

\subsection{Local registration model}
\label{sec:model}

Let the system consist of \mbox{$N$} sites of local dimension \mbox{$d_0$}, so that
\mbox{$d_S=d_0^{N}$} and a configuration is a string \mbox{$k=(k_1,\dots,k_N)$}. Let
\mbox{$P^{(i)}_a$} project site \mbox{$i$} onto the value \mbox{$a$} and act as the identity on all
other sites. The single-site dephasing map
\begin{equation}
\mathcal{D}_i[\sigma]\equiv\sum_{a=1}^{d_0}P^{(i)}_a\,\sigma\,P^{(i)}_a
\label{eq:Di}
\end{equation}
removes the off-diagonal elements between configurations that differ at site
\mbox{$i$} and leaves all others untouched. It is what a complete record of the
configuration of site \mbox{$i$} does to the density matrix. The complete dephasing
map of Sec.~\ref{sect:info_metrics} is the composition
\mbox{$\mathcal{D}_S=\mathcal{D}_1\circ\cdots\circ\mathcal{D}_N$}.

During the first interval the density matrix \mbox{$\sigma_k(t)$}, with
\mbox{$\sigma_k(0)=|k\rangle\langle k|$}, is taken to evolve as
\begin{equation}
\frac{d\sigma_k}{dt}=-\frac{i}{\hbar}\left[H,\sigma_k\right]
+\gamma_0\sum_{i=1}^{N}\left(\mathcal{D}_i[\sigma_k]-\sigma_k\right).
\label{eq:master}
\end{equation}
The second term describes an independent environment at every site that
registers the configuration of that site at the rate \mbox{$\gamma_0$}. It has a
direct reading: in each interval \mbox{$dt$} the environment of site \mbox{$i$} completely
registers the configuration of that site with probability \mbox{$\gamma_0dt$},
independently of the other sites,
\mbox{$\sigma_k\to(1-\gamma_0dt)\,\sigma_k+\gamma_0dt\,\mathcal{D}_i[\sigma_k]$}.

The dissipator is of Lindblad form~\cite{lindblad1976,gorini1976}
(Appendix~\ref{app:lindblad}). Microscopically it arises in
the Born-Markov limit, in which the baths keep no memory and the density matrix
obeys a time-local master equation, when each site is coupled to its own bath
through an operator that is diagonal in the configuration
basis~\cite{breuer2002}.

On its own it
applies the partial dephasing channel \mbox{$\Lambda_p$} of Eq.~(\ref{eq:Lambdap}) to
every site separately, with \mbox{$p=1-e^{-\gamma_0 t}$}. In
Sec.~\ref{sec:ramsey}, by contrast, \mbox{$\Lambda_p$} acted on the system as a
whole, which describes a collective environment that registers the entire
configuration in a single event.

This model rests on three
assumptions: (i) the environments are local and independent; (ii) they
register configurations without changing the configuration probabilities;
(iii) the evolution of the density matrix is Markovian, i.e., generated by
the time-local master equation~(\ref{eq:master}), and involves no active
removal of entropy, such as reset or measurement with feedback. Note that Markovian
evolution of the density matrix does not make the configuration process
divisible: the transition probabilities of Eq.~(\ref{eq:Gammas}) can still
violate Eq.~(\ref{eq:chapman}). In this sense the Hilbert-space description is a
Markovian embedding of an indivisible process~\cite{barandes2026deflationary}.

\subsection{Hiding and registration rates}
\label{sec:rates}

By Eq.~\eqref{eq:path_leakage_gap}, the hidden information is the difference between the maximal
and the registered entropy,
\mbox{$L(\sigma_k)=S_{\max}(\sigma_k)-S(\sigma_k)
=S(\mathcal{D}_S[\sigma_k])-S(\sigma_k)$}. Its time derivative therefore splits
into two terms,
\begin{equation}
\frac{dL(\sigma_k)}{dt}=R_{{\rm hide},k}-R_{{\rm reg},k},
\label{eq:balance}
\end{equation}
\begin{equation}
R_{{\rm hide},k}\equiv\frac{d}{dt}S\!\left(\mathcal{D}_S[\sigma_k]\right),
\qquad
R_{{\rm reg},k}\equiv\frac{d}{dt}S\!\left(\sigma_k\right).
\label{eq:rates}
\end{equation}
Under Eq.~(\ref{eq:master}) the two terms have separate physical origins.
Unitary evolution preserves \mbox{$S(\sigma_k)$}, so the Hamiltonian contributes only
to \mbox{$R_{{\rm hide},k}$}. Dephasing leaves the configuration probabilities
\mbox{$p^{(k)}_j\equiv\Gamma(t,0)_{jk}$} invariant, so the environment
contributes only to \mbox{$R_{{\rm reg},k}$}, which is the growth rate of the
environmental entropy of Eq.~\eqref{eq:actual_leakage}.

The hiding rate follows from the dynamics of the configuration
probabilities,
\begin{equation}
\begin{aligned}
\frac{dp^{(k)}_j}{dt}&=\frac{2}{\hbar}\,
{\rm Im}\sum_{l\neq j}H_{jl}\,(\sigma_k)_{lj},\\
R_{{\rm hide},k}&=-\sum_j\frac{dp^{(k)}_j}{dt}\log_2 p^{(k)}_j .
\end{aligned}
\label{eq:Rhide}
\end{equation}
Only the transverse elements \mbox{$H_{jl}$}, \mbox{$l\neq j$}, enter, each weighted by the
corresponding off-diagonal element of \mbox{$\sigma_k$}. The intrinsic scale of the
hiding rate is the energy uncertainty in the configuration \mbox{$k$},
\begin{equation}
\Delta H_k\equiv\Big(\sum_{j\neq k}|H_{jk}|^{2}\Big)^{1/2},
\label{eq:DeltaH}
\end{equation}
which contains the transverse elements only. By the Mandelstam-Tamm
relation~\cite{mandelstam1945}, the system cannot leave the configuration
\mbox{$k$} in a time shorter than \mbox{$\pi\hbar/(2\Delta H_k)$}. A Hamiltonian
without transverse elements is the trivial case: \mbox{$R_{{\rm hide},k}=0$}, the
density matrix remains \mbox{$|k\rangle\langle k|$}, and
\mbox{$\bar L=\bar\delta=0$} at all times. The same holds for pure
energy relaxation, such as the amplitude damping of a qubit, which lies
outside assumption (ii): it hides no configuration information, and its
transition matrix is divisible for every decay probability
(Sec.~\ref{sec:ramsey}).

Registration is irreversible. Since \mbox{$S(\sigma_k(0))=0$} and, as
shown below, \mbox{$R_{{\rm reg},k}\geq0$},
\begin{equation}
\begin{aligned}
L(\sigma_k)&=S_{\max}(\sigma_k)
-\int_0^{t}R_{{\rm reg},k}\,dt'\\
&\leq\log_2 d_S-\int_0^{t}R_{{\rm reg},k}\,dt' .
\end{aligned}
\label{eq:irreversible}
\end{equation}
The Hamiltonian can raise \mbox{$S_{\max}(\sigma_k)$} but cannot return what the
environment has registered. Configuration information can thus be hidden only for a limited time.

\begin{figure}[t]
\includegraphics[width=\columnwidth]{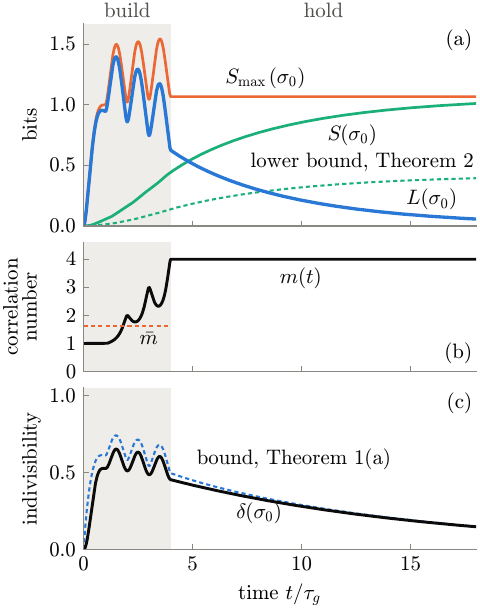}
\caption{Build and hold of a Greenberger-Horne-Zeilinger (GHZ) register of
\mbox{$N=4$} qubits under local
registration, Eq.~(\ref{eq:master}), with \mbox{$\gamma_0\tau_g=0.02$} and initial
configuration \mbox{$k=0$}. During the build (shaded), a Hadamard gate on site~1 and
three controlled-NOT gates from site~1 to the other sites, each a continuous
rotation of duration \mbox{$\tau_g$}, hide configuration information; during the
hold the Hamiltonian is switched off. (a)~The maximal registered entropy
\mbox{$S_{\max}(\sigma_0)$}, the registered entropy \mbox{$S(\sigma_0)$}, its lower bound from
Proposition~\ref{thm:reg}, and the hidden information
\mbox{$L(\sigma_0)$}. The peaks occur halfway
through each controlled-NOT gate, when the wave function temporarily spans
more configurations. (b)~The correlation number \mbox{$m(t)$} of Eq.~\eqref{eq:meff}, which for this circuit is the same for every initial configuration \mbox{$k$}, and its build average \mbox{$\bar{m}$} of Eq.~\eqref{eq:main} (dashed). (c)~The indivisibility \mbox{$\delta(\sigma_0)$}, with \mbox{$\mathcal{E}_2$}
the inverse of the noise-free evolution up to time \mbox{$t$}, and the bound of
Theorem~\ref{theorem:bound}(a)  (dashed).}
\label{fig:buildhold}
\end{figure}

Figure~\ref{fig:buildhold} illustrates the balance for a register of qubits
that is driven into a Greenberger-Horne-Zeilinger (GHZ) wave
function~\cite{greenberger1989},
\mbox{$(|0\cdots0\rangle+|1\cdots1\rangle)/\sqrt2$}, which hides which of two
configurations, differing on all sites, is realized, and then held. While the gates act, the hidden information grows
because the Hamiltonian hides information faster than the environments
register it. Once the gates stop, \mbox{$S_{\max}(\sigma_k)$} is constant,
\mbox{$R_{{\rm hide},k}=0$}, and the hidden information can only decrease. The
indivisibility follows the hidden information and stays below the bound of
Theorem~\ref{theorem:bound}(a) at all times. During the hold it
decays as \mbox{$e^{-4\gamma_0 t}$}, as Eq.~(\ref{eq:catdecay}) below predicts for
configurations that differ on \mbox{$m=4$} sites, and it approaches the bound as
registration completes.

\subsection{Local hidden information and correlation number}
\label{sec:meff}
The hidden information of Sec.~\ref{sect:info_metrics} is defined with
respect to an environment that registers the configuration as a whole. A local environment, by contrast, registers the configuration of a
single site. We therefore ask how much of the hidden information each site
exposes on its own, which defines the local hidden information, and at how
many sites each hidden bit is exposed, which defines the correlation number.
Like the metrics of Sec.~\ref{sect:info_metrics}, both are properties of
\mbox{$\sigma_k$} alone; they enter the dynamics through the registration rate, as we show in
Sec.~\ref{sec:regbound} below.

We define the local hidden information of site \mbox{$i$} as the entropy gained when only site \mbox{$i$}
is fully registered; for a density matrix \mbox{$\rho$},
\begin{equation}
L_i(\rho)\equiv S\!\left(\mathcal{D}_i[\rho]\right)-S(\rho)
=D\!\left(\rho\,\middle\|\,\mathcal{D}_i[\rho]\right),
\label{eq:DCi}
\end{equation}
where the second form follows from the identity of
Appendix~\ref{appendix:Umegaki-to-von-Neumann} applied to site \mbox{$i$}
alone~\cite{hiai1981,baumgratz2014}. Equivalently,
\mbox{$L_i(\sigma_k)$} is the drop of the hidden information when site \mbox{$i$} is registered,
\mbox{$L(\sigma_k)-L(\mathcal{D}_i[\sigma_k])$}.

Averaging over the initial configurations as in Eq.~(\ref{eq:C_quantum_def}),
\mbox{$\bar L_i\equiv d_S^{-1}\sum_kL_i(\sigma_k)$}, we define the
\emph{correlation number} and the \emph{correlated hidden information},
\begin{equation}
\begin{aligned}
m_{\rm eff}&\equiv\frac{\sum_{i}\bar L_i}{\bar L},\\
\bar T&\equiv\sum_{i}\bar L_i-\bar L
=\left(m_{\rm eff}-1\right)\bar L .
\end{aligned}
\label{eq:meff}
\end{equation}
Since
\mbox{$0\leq L_i(\sigma_k)\leq L(\sigma_k)\leq\sum_{i}L_i(\sigma_k)$}
(Lemma~\ref{lem:DCi}, Appendix~\ref{app:local}),
\mbox{$1\leq m_{\rm eff}\leq N$} and \mbox{$\bar T\geq0$}. The
correlation number is the average number of sites at which each hidden bit is
exposed to a local environment. We call indivisible dynamics \emph{correlated} when
\mbox{$m_{\rm eff}>1$}, that is, when its hidden information is exposed to more
than one local environment.

As long as nothing has been registered, \mbox{$\sigma_k$} is of rank one and these quantities reduce to classical entropies of the configuration distribution \mbox{$p^{(k)}$}: \mbox{$L(\sigma_k)=H(p^{(k)})$} and \mbox{$L_i(\sigma_k)=H(p^{(k)}_i)$}, where \mbox{$p^{(k)}_i$} is the marginal distribution of site \mbox{$i$}. The correlated hidden information of a single initial configuration, \mbox{$T(\sigma_k)\equiv\sum_iL_i(\sigma_k)-L(\sigma_k)$}, then equals \mbox{$\sum_iH(p^{(k)}_i)-H(p^{(k)})$}, the total correlation of the configuration distribution, i.e., the number of bits by which the site configurations are redundant with one another.

The correlated hidden information \mbox{$\bar T$} vanishes in two cases. When
\mbox{$\sigma_k$} is diagonal, no configuration information is hidden and
\mbox{$\bar L_i=\bar L=0$}, however strongly the configuration
probabilities are correlated. When the sites evolve independently,
\mbox{$\sigma_k=\bigotimes_i\sigma^{(i)}$}, the hidden information is additive and
\mbox{$\sum_i\bar L_i=\bar L$}. A nonzero \mbox{$\bar T$} therefore requires
hidden information and correlation together. Table~\ref{tab:meff} lists representative cases.

The relation between \mbox{$\bar T$} and entanglement is one-sided. If
\mbox{$T(\sigma_k)>S(\sigma_k)$}, that is, if the correlated hidden information
exceeds the entropy that the environment has registered, then
\mbox{$\sigma_k$} is not separable: at least one site is entangled with the
remaining sites (Lemma~\ref{lem:separable}, Appendix~\ref{app:local}). In
particular, as long as nothing has been registered, any nonzero
\mbox{$T(\sigma_k)$} signals entanglement; this is the case for the
GHZ and W entries of Table~\ref{tab:meff}. The converse
does not hold: a cluster wave function is entangled, yet its configuration
distribution is uniform and \mbox{$\bar T=0$}.

A correlation number larger than one can also arise for a separable
\mbox{$\sigma_k$}, once some information has been registered. For example, the
separable density matrix \mbox{$(I+X^{\otimes N})/2^{N}$} of \mbox{$N$} qubits, with
\mbox{$X$} the Pauli matrix that exchanges the two values of a site, has
\mbox{$L(\sigma_k)=1$} and \mbox{$T(\sigma_k)=S(\sigma_k)=N-1$}, and thus a
correlation number equal to \mbox{$N$}; but all but one of its \mbox{$N$} bits
have already been registered. In general, if every \mbox{$\sigma_k$} is
separable and at most a fraction \mbox{$\epsilon$} of the information has been
registered, \mbox{$\bar L\geq(1-\epsilon)\,\bar S_{\max}$}, then
\mbox{$\bar T\leq\bar S=\bar S_{\max}-\bar L$} by Lemma~\ref{lem:separable}
and Eq.~(\ref{eq:Smax_split}),
and by Eq.~(\ref{eq:meff}), \mbox{$m_{\rm eff}\leq(1-\epsilon)^{-1}$}.
However, for the correlation number to grow with \mbox{$N$} while most of the
configuration information is still hidden, entanglement is required.

\begin{table}[t]
\caption{Hidden information, total local hidden information, correlation number and
correlated hidden information, in bits, for representative \mbox{$N$}-site cases
before any registration. Each case is specified by its wave function. ``Independent'' is the uniform product over sites.
The last three rows are for qubits (\mbox{$d_0=2$}): GHZ is
\mbox{$(|0\cdots0\rangle+|1\cdots1\rangle)/\sqrt2$}~\cite{greenberger1989}, W is
the uniform superposition of the \mbox{$N$} configurations with a single
\mbox{$1$}~\cite{dur2000}, and ``Cluster'' is the cluster
wave function~\cite{briegel2001}, for which all \mbox{$2^{N}$} configurations have
equal probability. \mbox{$H_2$} is the binary entropy and
\mbox{$h_N\equiv N H_2(1/N)$}.}
\label{tab:meff}
\begin{tabular}{@{}lcccc@{}}
\hline\hline
Wave function & \mbox{$\bar L$} & \mbox{$\sum_i\bar L_i$} & \mbox{$m_{\rm eff}$} & \mbox{$\bar T$}\\
\hline
Independent & \mbox{$N\log_2 d_0$} & \mbox{$N\log_2 d_0$} & \mbox{$1$} & \mbox{$0$}\\
GHZ & \mbox{$1$} & \mbox{$N$} & \mbox{$N$} & \mbox{$N-1$}\\
W & \mbox{$\log_2 N$} & \mbox{$h_N$} & \mbox{$h_N/\log_2 N$} & \mbox{$h_N-\log_2 N$}\\
Cluster & \mbox{$N$} & \mbox{$N$} & \mbox{$1$} & \mbox{$0$}\\
\hline\hline
\end{tabular}
\end{table}

\subsection{Registration rate bound}
\label{sec:regbound}

\begin{proposition}[Registration rate]
\label{thm:reg}
Under Eq.~(\ref{eq:master}), for every initial configuration \mbox{$k$},
\begin{equation}
\begin{aligned}
R_{{\rm reg},k}
&=\gamma_0\sum_{i=1}^{N}\left[L_i(\sigma_k)
+D\!\left(\mathcal{D}_i[\sigma_k]\,\middle\|\,\sigma_k\right)\right]\\
&\geq\gamma_0\sum_{i=1}^{N}L_i(\sigma_k) .
\end{aligned}
\label{eq:Rreg}
\end{equation}
Averaged over the initial configurations,
\begin{equation}
\bar R_{\rm reg}\equiv\frac{1}{d_S}\sum_{k=1}^{d_S}R_{{\rm reg},k}
\geq\gamma_0\sum_{i=1}^{N}\bar L_i=\gamma_0\,m_{\rm eff}\,\bar L .
\label{eq:Rreg_avg}
\end{equation}
\end{proposition}

\begin{proof}
For a trace-preserving evolution,
\[
\frac{dS(\sigma_k)}{dt}=-{\rm Tr}\,(\dot\sigma_k\log_2\sigma_k).
\]
The commutator term
of Eq.~(\ref{eq:master}) does not contribute. The dephasing term gives
\[
\gamma_0\sum_i\left[-{\rm Tr}\,(\mathcal{D}_i[\sigma_k]\log_2\sigma_k)
-S(\sigma_k)\right],
\]
and
\[
-{\rm Tr}\,(\mathcal{D}_i[\sigma_k]\log_2\sigma_k)
=S(\mathcal{D}_i[\sigma_k])
+D(\mathcal{D}_i[\sigma_k]\,\|\,\sigma_k).
\]
The inequality is the non-negativity of the relative entropy, and
Eq.~(\ref{eq:Rreg_avg}) follows by averaging and Eq.~(\ref{eq:meff}).
\end{proof}

Proposition~\ref{thm:reg} shows that the registration rate
is bounded from below by a rate proportional to the
correlation number. For a wave function that hides which of two
configurations, differing on \mbox{$m$} sites, is realized, it reproduces the
known growth of the decoherence rate with \mbox{$m$}~\cite{durbriegel2004}.

When \mbox{$\sigma_k$} is not of full rank the relative entropy in
Eq.~(\ref{eq:Rreg}) may diverge. This is the logarithmic short-time
singularity of the entropy of a density matrix that is nearly of rank
one~\cite{fannes1973,wehrl1978};
it is integrable, and the lower bound remains valid. Integrating it, and
using Eq.~(\ref{eq:irreversible}),
\begin{equation}
L(\sigma_k(\tau))\leq S_{\max}(\sigma_k(\tau))
-\gamma_0\int_0^{\tau}\sum_{i=1}^{N}L_i(\sigma_k(t))\,dt .
\label{eq:Lgbound}
\end{equation}
Averaging over \mbox{$k$}, with
\mbox{$\bar S^{(\tau)}_{\max}\equiv d_S^{-1}\sum_k S_{\max}(\sigma_k(\tau))$},
\begin{equation}
\bar L^{(\tau)}\leq\bar S^{(\tau)}_{\max}
-\gamma_0\int_0^{\tau}m_{\rm eff}(t)\,\bar L^{(t)}\,dt .
\label{eq:Cqbound}
\end{equation}

Let \mbox{$\epsilon$} be the fraction of the hidden information that is allowed to
be registered, i.e., require
\mbox{$\bar L^{(\tau)}\geq(1-\epsilon)\,\bar S^{(\tau)}_{\max}$}.
Equation~(\ref{eq:Cqbound}) then gives the necessary condition
\begin{equation}
\bar m\,\gamma_0\,\tau\leq\epsilon,
\qquad
\bar m\equiv\frac{1}{\tau}\int_0^{\tau}
\frac{m_{\rm eff}(t)\,\bar L^{(t)}}{\bar S^{(\tau)}_{\max}}\,dt .
\label{eq:main}
\end{equation}
The build-averaged correlation number \mbox{$\bar m$} accounts for the fact that
sites whose configuration is not yet hidden leak nothing. It is of the
order of the final \mbox{$m_{\rm eff}$}.
If the information is subsequently kept hidden
for a time \mbox{$\tau_{\rm hold}$}, the term
\mbox{$m_{\rm eff}\,\gamma_0\,\tau_{\rm hold}$} is added to the left-hand side.

For a GHZ wave function grown one site at a time, \mbox{$\bar m\simeq N/2$} for large \mbox{$N$}. Figure~\ref{fig:buildhold}(b) shows the build for \mbox{$N= 4$}: each controlled-NOT gate raises \mbox{$m(t)$} by one by its end, and \mbox{$\bar m\simeq1.6$}. During the hold \mbox{$m(t) = 4$}, the rate, in units of \mbox{$\gamma_0$}, at which the indivisibility in Fig.~\ref{fig:buildhold}(c) decays.

\subsection{Consequences for indivisibility}
\label{sec:indiv}

Combining Eq.~(\ref{eq:Cqbound}) with Theorem~\ref{theorem:bound}(b) bounds the
indivisibility by the hidden information that survives registration,
\begin{equation}
\left(\bar\delta^{(\tau)}\right)^{2}\leq\kappa
\left(\frac{d_S}{d_S-1}\right)^{2}
\left[\bar S^{(\tau)}_{\max}
-\gamma_0\int_0^{\tau}m_{\rm eff}(t)\,\bar L^{(t)}\,dt\right],
\label{eq:Deltabound}
\end{equation}
and Eq.~(\ref{eq:Lgbound}) with Theorem~\ref{theorem:bound}(a) gives the
corresponding bound for each \mbox{$\delta(\sigma_k(\tau))$}.

When all the hidden configurations differ from one another on the same
number of sites, the bound can be replaced by an exact decay law. Suppose
all nonzero off-diagonal elements of \mbox{$\sigma_k$} connect configurations that
differ on exactly \mbox{$m$} sites, and let the information be
kept hidden with the Hamiltonian switched off. Each such element decays
as \mbox{$e^{-m\gamma_0 t}$}, so
\mbox{$\sigma_k(t)-\mathcal{D}_S[\sigma_k(t)]
=e^{-m\gamma_0 t}\left(\sigma_k(0)-\mathcal{D}_S[\sigma_k(0)]\right)$}, and by
the linearity of \mbox{$\mathcal{E}_2$} in Eq.~(\ref{eq:delta_rho}),
\begin{equation}
\delta(\sigma_k(t))=e^{-m\gamma_0 t}\,\delta(\sigma_k(0))
\qquad\text{for every }\mathcal{E}_2 .
\label{eq:catdecay}
\end{equation}
Indivisibility decays exponentially in the number of sites on which the
hidden configurations differ.

Two Ramsey sequences, both extensions of Sec.~\ref{sec:ramsey} to local
registration, illustrate the two extremes.

\emph{Product Ramsey sequence.} Let the unitary \mbox{$U$} of
Sec.~\ref{sec:ramsey} be a product of single-site Fourier transforms, so that
the sites evolve independently and \mbox{$\sigma_k$} is a product over sites. Each
site then undergoes the sequence of Sec.~\ref{sec:ramsey} on its own, and the
hidden information is additive,
\mbox{$\bar L=N\,\bar L(p)\big|_{d_S\to d_0}$}, with
\mbox{$\bar L(p)$} given by Eq.~(\ref{eq:Cq_ramsey}) and
\mbox{$p=1-e^{-\gamma_0 t}$}. The hidden information grows in proportion to
\mbox{$N$}, while \mbox{$m_{\rm eff}=1$}, so that its decay time is independent
of \mbox{$N$}.

\emph{GHZ Ramsey sequence.} For qubits, let the first unitary be a Hadamard
gate on site \mbox{$1$} followed by controlled-NOT gates from site \mbox{$1$} to all other
sites, and let \mbox{$\mathcal{E}_2$} invert it. Every initial configuration is
then taken to a GHZ-type wave function, which hides which of two
configurations, differing on all \mbox{$N$} sites, is realized. The sequence
reduces to the \mbox{$d_S=2$} Ramsey sequence of Sec.~\ref{sec:ramsey} with
\mbox{$p\to p_N\equiv1-e^{-N\gamma_0 t}$}, apart from the normalization of
\mbox{$\bar\delta$}:
\begin{equation}
\bar L^{(t)}=1-H_2\!\left(\frac{p_N}{2}\right),
\qquad
\bar\delta^{(t)}=\frac{d_S}{d_S-1}\,\frac{e^{-N\gamma_0 t}}{2} .
\label{eq:GHZramsey}
\end{equation}
The hidden information is at most one bit for every
\mbox{$N$}, while \mbox{$m_{\rm eff}=N$}, so that the decay times of
\mbox{$\bar L$} and \mbox{$\bar\delta$} are shorter than in the product case by
the factor \mbox{$N$}.

The budget \mbox{$\epsilon$} of Eq.~(\ref{eq:main}) can be restated in terms of
other measures. Consider a process that hides which of two configurations,
differing on \mbox{$m$} sites, is realized, and keeps this information hidden for a
time \mbox{$\tau$}. Its correlation number is \mbox{$m_{\rm eff}=m$}
(the GHZ entry of Table~\ref{tab:meff} with \mbox{$N\to m$}), so that \mbox{$\bar m\simeq m$} and the left-hand side of
Eq.~(\ref{eq:main}) is \mbox{$m\gamma_0\tau$}. By Eq.~(\ref{eq:catdecay}), the
fraction of the indivisibility lost in the same time is
\mbox{$1-e^{-m\gamma_0\tau}\simeq m\gamma_0\tau$}. To first order in
\mbox{$\gamma_0\tau$}, the condition of Eq.~(\ref{eq:main}) therefore states that
at most a fraction \mbox{$\epsilon$} of the indivisibility is lost, and \mbox{$\epsilon$}
can be read as the allowed fractional loss of \mbox{$\bar\delta$}.

The budget can also be expressed through the average fidelity
\mbox{$\bar F$} between \mbox{$\sigma_k(\tau)$} and its counterpart in the absence
of registration. To first order in \mbox{$\gamma_0\tau$}
(Appendix~\ref{app:fidelity}),
\begin{equation}
1-\bar F\leq(\ln2)\,\epsilon\,\bar S^{(\tau)}_{\max}.
\label{eq:fidelityeps}
\end{equation}
The budget \mbox{$\epsilon$} thus also bounds the infidelity per bit of
configuration information. The fidelity, however, is sensitive only to the
total local hidden information,
\mbox{$\sum_i\bar L_i=m_{\rm eff}\,\bar L$}. It does not distinguish the
GHZ sequence (\mbox{$m_{\rm eff}=N$}, \mbox{$\bar L=1$}) from the product sequence
(\mbox{$m_{\rm eff}=1$}, \mbox{$\bar L=N$}), whereas \mbox{$\bar L$} and \mbox{$\bar\delta$} do.

\begin{figure}[t]
\includegraphics[width=\columnwidth]{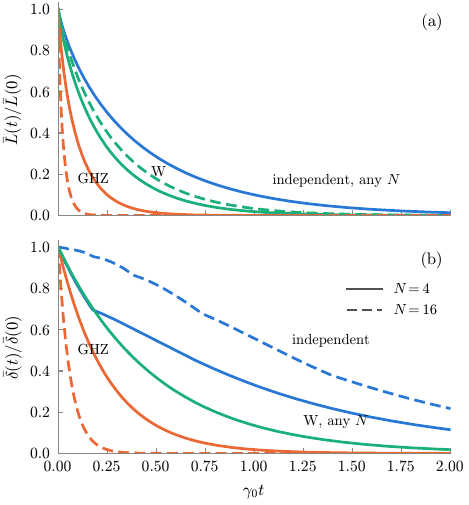}
\caption{Local registration of three wave functions of \mbox{$N=4$} (solid) and
\mbox{$N=16$} (dashed) sites, each held with the Hamiltonian switched off.
(a)~Hidden information relative to its initial value. (b)~Indivisibility relative to
its initial value, with \mbox{$\mathcal{E}_2$} the inverse of the unitary that
prepared the wave function. ``Independent'' is the uniform product over
sites; GHZ and W are as in Table~\ref{tab:meff}.}
\label{fig:decay}
\end{figure}

Figure~\ref{fig:decay} compares the two sequences, together with the W wave
function of Table~\ref{tab:meff}, whose configurations differ on two sites
only. In the independent case, \mbox{$\bar L$} decays at the same relative rate
for every \mbox{$N$}, but \mbox{$\bar\delta$} decays more slowly as \mbox{$N$}
grows: it compares joint distributions over all \mbox{$N$} sites, in which the
small deviations of the individual sites from their divisible distributions,
each of order \mbox{$e^{-\gamma_0t}$}, accumulate. It therefore remains of order
unity until registration has reduced
\mbox{$\bar L\approx Ne^{-2\gamma_0t}/(2\ln2)$} to about one bit, that is, until
\mbox{$\gamma_0t\approx\tfrac12\ln N$}. The GHZ curves, in contrast, become
\mbox{$N$} times steeper, and for the W wave function \mbox{$\bar\delta$} decays as
\mbox{$e^{-2\gamma_0t}$} for every \mbox{$N$}.

\subsection{Size limit on the correlation number}
\label{sec:size}

Equation~(\ref{eq:main}) becomes a limit on size once the time needed to
establish the correlations is bounded from below. Let \mbox{$\hbar\omega_{\perp}$} be the
transverse energy uncertainty of a single site, i.e., Eq.~(\ref{eq:DeltaH})
evaluated for one site, so that \mbox{$\omega_{\perp}$} is its configuration-mixing angular
frequency. By the Mandelstam-Tamm relation each site needs at least
\mbox{$\pi/(2\omega_{\perp})$} to leave its configuration, so
\mbox{$\tau_{\rm build}\gtrsim1/\omega_{\perp}$}. For geometrically
local interactions in \mbox{$D$} dimensions, correlations spread at a finite
speed~\cite{lieb1972,bravyi2006}, so correlating
the hidden information over \mbox{$m$} sites requires
\mbox{$\tau_{\rm build}\gtrsim m^{1/D}/\omega_{\perp}$}. Defining the intensive quality
factor
\begin{equation}
\Theta_c\equiv\frac{\omega_{\perp}}{\gamma_0},
\label{eq:Thetac}
\end{equation}
the number of transverse operations per single-site registration time,
Eq.~(\ref{eq:main}) yields, up to factors of order unity,
\begin{equation}
m^{\,1+1/D}\lesssim\epsilon\,\Theta_c
\quad\text{(local)},
\qquad
m\lesssim\epsilon\,\Theta_c
\quad\text{(all-to-all)}.
\label{eq:mcrit}
\end{equation}

The bound distinguishes three classes of processes. Processes that hide no
configuration information are divisible by
Theorem~\ref{theorem:bound}; they have nothing to register and are
unconstrained, however strongly their configuration probabilities are
correlated. Indivisible processes in which the sites evolve independently
have \mbox{$m_{\rm eff}=1$} and obey the intensive condition
\mbox{$\gamma_0\tau_{\rm build}\lesssim\epsilon$} for any \mbox{$N$}. Only indivisible
processes whose correlation number grows with size are limited by
Eq.~(\ref{eq:mcrit}). The trade-off is between the
fraction of indivisibility that is retained and the degree of correlation:
by Eq.~(\ref{eq:catdecay}), with \mbox{$\bar m\simeq m$} and
\mbox{$\gamma_0\tau_{\rm build}\gtrsim m^{1/D}/\Theta_c$},
\begin{equation}
\frac{\bar\delta}{\bar\delta_{\rm ideal}}\lesssim
\exp\!\left(-\frac{m^{1+1/D}}{\Theta_c}\right)
\label{eq:deltam}
\end{equation}
for local interactions, and \mbox{$\exp(-m/\Theta_c)$} for all-to-all ones,
up to a factor of order unity in the exponent. Therefore, a process that hides which of
several macroscopically distinct configurations is realized cannot be
sustained, while a macroscopic number of constituents that each evolve
indivisibly, but independently of one another, can. A coherent light beam is
an example of the latter: divided into \mbox{$N$} cells, each a site whose
configuration is its photon number, it is a product of coherent states of the
cells, so that \mbox{$m_{\rm eff}=1$} while its hidden information grows in
proportion to \mbox{$N$}.

Importantly, the relevant distinction is neither
between entangled and unentangled wave functions nor between small and large
ones. For example, a single-photon beam is described by the W wave function of
Table~\ref{tab:meff}. It is entangled across all \mbox{$N$} cells, and its hidden
information, \mbox{$\log_2N$}, grows with the size of the beam. Yet any two of
its configurations differ on two sites only, and its correlation number,
\mbox{$h_N/\log_2N\simeq1+1/\ln N$}, approaches one. By
Eq.~(\ref{eq:catdecay}) with \mbox{$m=2$}, its indivisibility decays as
\mbox{$e^{-2\gamma_0t}$} for every \mbox{$N$} (Fig.~\ref{fig:decay}), and its
extent is not limited.

\subsection{Scope}
\label{sec:scope}

Three limitations should be kept in mind. First, the sites are taken to be
elementary constituents of small local dimension with a single registration
rate. For a site of large local dimension, such as a field mode, the
registration rate depends on the separation between the hidden values,
and \mbox{$m$} should be replaced by the rate-weighted distance
\mbox{$\sum_i\gamma_i(j_i,k_i)/\gamma_0$}. Second, the environments are assumed
local and independent; a collective environment modifies the single-site map
\mbox{$\mathcal{D}_i$}. Third, the model excludes active entropy removal.
Quantum error correction continually resets ancillary systems and is
therefore not constrained by Eq.~(\ref{eq:mcrit}); we return to it in
Sec.~\ref{sec:qec}.

Assumption (ii) can be relaxed to environments that also change the
configuration probabilities, such as population decay or thermal relaxation,
provided they map diagonal density matrices to diagonal ones. The
registration rate in Eq.~(\ref{eq:balance}) is then replaced by a loss rate
\mbox{$R_{{\rm loss},k}$}, the total contribution of all environments,
\begin{equation}
\frac{dL(\sigma_k)}{dt}=R_{{\rm hide},k}-R_{{\rm loss},k},
\label{eq:balance_relax}
\end{equation}
with \mbox{$R_{{\rm hide},k}$} still given by Eq.~(\ref{eq:Rhide}). Since such
environments never hide configuration information, the lower bound of
Proposition~\ref{thm:reg} still holds for \mbox{$R_{{\rm loss},k}$}
(Lemma~\ref{lem:relax}, Appendix~\ref{app:relax}). The irreversibility of
Eq.~(\ref{eq:irreversible}), however, does not carry over: a
population-changing environment can lower the registered entropy, for
example by relaxing the system toward a single configuration, and thus
exports entropy. The size limit of
Eq.~(\ref{eq:mcrit}) must then be replaced by a condition on the steady
hiding rate, which we do not pursue here.

Within these limits, the qualitative conclusion agrees with established
decoherence theory and experiment~\cite{zurek2003,brune1996}. What the
present framework adds is a quantitative formulation in terms of the
average hidden information \mbox{$\bar L$}: an exact balance between hiding and
registration, the correlated hidden information \mbox{$\bar T$} as the quantity that
controls the size dependence, and, through Theorem~\ref{theorem:bound}, a
direct link to dynamical indivisibility.

\section{Implications for quantum computers}
\label{sec:qc}

A quantum computer is engineered to sustain the very class of processes
that Sec.~\ref{sec:balance} limits: indivisible processes whose
correlation number grows with size. We therefore ask what the registration balance
implies for a register without error correction, for the control fields, and
for an error-corrected machine. The size of an unprotected register is
limited by the quality factor \mbox{$\Theta_c$}. The control fields add a
registration channel that is intensive. Error correction removes the size
limit altogether, because it violates the one assumption on which the limit
rests: it exports the registered entropy. The thermodynamic price of this
export is extensive but negligibly small.

\subsection{The processor as a registration problem}
\label{sec:qcmap}

The sites of Sec.~\ref{sec:model} are the physical qubits (\mbox{$d_0=2$}) and the
configuration basis is the computational basis. The configuration-mixing
terms of the Hamiltonian are the gates; the duration \mbox{$\tau_g$} of an
entangling gate plays the role of \mbox{$1/\omega_{\perp}$}. The registration rate is the
rate at which the configuration of a single qubit is registered,
\mbox{$\gamma_0=1/T_2$}, where \mbox{$T_2$} is the measured dephasing time. The
quality factor of Eq.~(\ref{eq:Thetac}) becomes
\begin{equation}
\Theta_c=\frac{T_2}{\tau_g}\equiv\frac{1}{q},
\qquad
q\equiv\gamma_0\tau_g ,
\label{eq:q}
\end{equation}
where \mbox{$q$} is the probability that the configuration of one qubit is
registered during one gate.

\subsection{Registers without error correction}
\label{sec:unprotected}

Consider first a register driven into a GHZ-type wave function, which hides
which of two configurations, differing on \mbox{$m$} qubits, is realized. By
Eq.~(\ref{eq:catdecay}) the fraction of its indivisibility that survives the
preparation is
\begin{equation}
\begin{aligned}
\frac{\bar\delta}{\bar\delta_{\rm ideal}}
&=\exp\!\left[-\gamma_0\!\int_0^{\tau_{\rm build}}\!m(t)\,dt\right]\\
&\simeq\exp\!\left[-c_D\,q\,m^{1+1/D}\right],
\end{aligned}
\label{eq:ghzsurvival}
\end{equation}
where \mbox{$m(t)$} is the number of qubits on which the two configurations differ
at time \mbox{$t$}, and \mbox{$c_D$} is a geometric factor fixed by the connectivity.
Growing the correlated region outward from one qubit with nearest-neighbor
gates gives \mbox{$c_1=1/4$} on a line and \mbox{$c_2\simeq0.24$} on a square lattice.
With all-to-all connectivity and parallel gates the number of correlated
qubits doubles in every layer, the exponent becomes \mbox{$c\,q\,m$} with
\mbox{$1\leq c\leq2$}, and the factor \mbox{$m^{1/D}$} is absent. Allowing a fractional
loss \mbox{$\epsilon$} gives
\begin{equation}
m\lesssim\left(\frac{\Theta_c}{c_D}\,
\ln\frac{1}{1-\epsilon}\right)^{D/(D+1)},
\label{eq:munprotected}
\end{equation}
which agrees with Eq.~(\ref{eq:mcrit}) for small \mbox{$\epsilon$} and up to
factors of order unity.

A general computation is not of this special class, and what it requires is
a high fidelity between the final density matrix and its counterpart in the
absence of registration. By
Eq.~(\ref{eq:fidelity}), for \mbox{$N$} qubits with uniform site marginals and a
circuit of depth \mbox{$D_c$} in units of \mbox{$\tau_g$},
\begin{equation}
1-\bar F\simeq\frac{q}{2}\,N D_c
\quad\Longrightarrow\quad
N D_c\lesssim2\,\epsilon_F\,\Theta_c ,
\label{eq:volume}
\end{equation}
where \mbox{$\epsilon_F$} is the allowed infidelity. For uniform site marginals,
Eq.~(\ref{eq:fidelityeps}) holds with \mbox{$\ln2$} replaced by \mbox{$1/2$}, so that
\mbox{$\epsilon_F$} corresponds to \mbox{$\epsilon\,\bar S_{\max}/2$}, with \mbox{$\epsilon$} the
budget of Eq.~(\ref{eq:main}). The space-time volume of an
unprotected computation is bounded by the quality factor. Both bounds are
necessary conditions set by registration alone. Control errors that do not
register configurations, such as over-rotations and leakage, reduce the
attainable sizes further.

\subsection{Control fields as a registration channel}
\label{sec:drive}

A gate is driven by a pulse that contains a finite number \mbox{$N_{\rm ph}$} of
photons. The pulse becomes weakly correlated with the qubit: by energy
conservation, its photon number records whether the configuration of the
qubit was changed. A pulse with a mean of \mbox{$N_{\rm ph}$} photons conceals this
record only up to a probability of order
\mbox{$1/N_{\rm ph}$}~\cite{geabanacloche2002,vanenk2002}.
The driving field is therefore an additional local environment, and the
registration probability per gate is
\begin{equation}
q=\frac{\tau_g}{T_2}+\frac{c_\theta}{N_{\rm ph}},
\label{eq:qdrive}
\end{equation}
where \mbox{$c_\theta$} is of order unity; the simplest single-mode estimate for a
rotation by the angle \mbox{$\theta$} gives \mbox{$c_\theta=\theta^{2}/16$}. Keeping the
second term below a target \mbox{$q$} requires
\begin{equation}
N_{\rm ph}\gtrsim\frac{c_\theta}{q},
\qquad
E_{\rm pulse}\gtrsim\frac{c_\theta\,\hbar\omega_{\rm field}}{q}.
\label{eq:Nph}
\end{equation}
This is a minimal energy per gate. It is intensive: it does not grow with
the size of the register, and the total control energy grows only in
proportion to the number of gates. A field that is shared by many qubits is
a collective environment and lies outside the assumptions of
Sec.~\ref{sec:model}; we do not treat it here.

\subsection{Error correction as entropy export}
\label{sec:qec}

The size limit of Sec.~\ref{sec:balance} rests on assumption (iii) of
Sec.~\ref{sec:model}: the entropy registered by the environments is never
removed, so the hidden information can only decrease. Quantum error
correction violates this assumption by design. Syndrome extraction transfers
the registered entropy to ancillary qubits, and resetting the ancillas
exports it. The registration balance then bounds not the size of the machine
but the rate at which entropy must be exported. In steady operation this
rate is at least the registration rate of Proposition~\ref{thm:reg},
\begin{equation}
\dot S_{\rm out}\;\geq\;\gamma_0\sum_{i}\bar L_i\;\simeq\;\gamma_0\,N_{\rm phys},
\label{eq:Sout}
\end{equation}
since the configuration probabilities of each physical qubit of an encoded
register are typically uniform, so that \mbox{$\bar L_i\simeq1$} bit. Here
\mbox{$N_{\rm phys}$} is the number of physical qubits.

It is at this point, and only here, that Landauer's principle applies: the
reset of an ancilla is an erasure. If the ancillas are reused, exporting
\mbox{$\dot S_{\rm out}$} into a reservoir at temperature \mbox{$T$} dissipates at
least~\cite{landauer1961}
\begin{equation}
P_{\rm diss}\;\geq\;k_BT\ln2\;\gamma_0\,N_{\rm phys}.
\label{eq:Pdiss}
\end{equation}
This demand is extensive, and it is met by a cooling power that is also
extensive. It sets no limit on the size of the machine.

What remains is an intensive condition. Correction succeeds when the
registration probability per qubit and per correction cycle of duration
\mbox{$\tau_{\rm cyc}$} is below the threshold of the
code~\cite{aharonov2008},
\begin{equation}
q_{\rm cyc}\equiv\gamma_0\,\tau_{\rm cyc}<q_{\rm th}
\quad\Longleftrightarrow\quad
\frac{T_2}{\tau_{\rm cyc}}>\frac{1}{q_{\rm th}} .
\label{eq:threshold}
\end{equation}
Below threshold, a code of distance \mbox{$d$} hides the logical configuration from
any set of fewer than \mbox{$d$} local environments, and the logical registration
probability per cycle is suppressed exponentially,
\begin{equation}
q_L\simeq A\left(\frac{q_{\rm cyc}}{q_{\rm th}}\right)^{(d+1)/2},
\label{eq:qL}
\end{equation}
with \mbox{$A\simeq0.1$} and \mbox{$q_{\rm th}\simeq10^{-2}$} for the surface
code~\cite{fowler2012}.

The balance of Sec.~\ref{sec:balance} now applies at the logical level, with
the logical qubits as sites and \mbox{$q_L$} as their registration probability. For
\mbox{$N_L$} logical qubits and \mbox{$D_L$} logical cycles, Eq.~(\ref{eq:volume}) reads
\begin{equation}
N_L D_L\lesssim\frac{2\,\epsilon_F}{q_L},
\label{eq:logicalvolume}
\end{equation}
which is the familiar requirement that the logical error rate be smaller
than the inverse space-time volume of the algorithm. Because \mbox{$q_L$} falls
exponentially with \mbox{$d$}, the requirement is met by
\begin{equation}
d\gtrsim\frac{2\ln\!\left[A\,N_LD_L/(2\epsilon_F)\right]}
{\ln\!\left(q_{\rm th}/q_{\rm cyc}\right)}-1 ,
\qquad
N_{\rm phys}\simeq2d^{2}N_L .
\label{eq:distance}
\end{equation}
The physical footprint grows as \mbox{$N_L\ln^{2}(N_LD_L)$}, and by
Eq.~(\ref{eq:Pdiss}) so does the minimal dissipated power. The registration
balance thus places no upper limit on the number of logical qubits. For
example, \mbox{$N_LD_L=10^{12}$} with a total failure probability \mbox{$\epsilon_F=0.1$}
requires \mbox{$q_L\lesssim2\times10^{-13}$} per logical qubit and cycle. With
\mbox{$q_{\rm cyc}/q_{\rm th}=0.1$} this is reached at \mbox{$d=23$}, i.e., with about
\mbox{$10^{3}$} physical qubits per logical qubit.

\subsection{Examples}
\label{sec:qcexamples}

Table~\ref{tab:platforms} evaluates these relations for two platforms with
representative parameters. The photon numbers per pulse are estimated
in Appendix~\ref{app:platforms}. For comparison, GHZ-type registers have
been prepared with up to \mbox{$32$} trapped
ions~\cite{monz2011,pogorelov2021,moses2023} and up to \mbox{$120$}
superconducting qubits~\cite{song2019,mooney2021,bao2024,javadiabhari2025}.
These sizes lie below the unprotected limits of Table~\ref{tab:platforms},
consistent with the statement that registration alone is not what limits
them in present devices. The \mbox{$120$}-qubit register was reached with two
techniques that the balance accounts for~\cite{javadiabhari2025}. Parity
checks on ancillary qubits detect part of the errors, a partial form of the
entropy export of Sec.~\ref{sec:qec}. Temporary uncomputation returns the
earliest qubits to a fixed configuration while the register is grown and
re-entangles them at the end; this reduces the integral
\mbox{$\int m(t)\,dt$} in Eq.~(\ref{eq:ghzsurvival}).

\begin{table}[t]
\caption{Registration balance for two platforms, with representative
parameters. The unprotected size \mbox{$m$} is Eq.~(\ref{eq:munprotected}) for
\mbox{$\epsilon=1/2$}; \mbox{$q_{\rm drive}=\pi^{2}/(16N_{\rm ph})$} is the second term of
Eq.~(\ref{eq:qdrive}) for a \mbox{$\pi$} pulse; the last row is
Eq.~(\ref{eq:Pdiss}) per physical qubit.}
\label{tab:platforms}
\begin{tabular}{@{}lcc@{}}
\hline\hline
 & Transmons & Trapped ions\\
\hline
Reservoir temperature \mbox{$T$} & \mbox{$20$}~mK & \mbox{$300$}~K\\
Dephasing time \mbox{$T_2$} & \mbox{$200~\mu$}s & \mbox{$10$}~s\\
Gate time \mbox{$\tau_g$} & \mbox{$40$}~ns & \mbox{$100~\mu$}s\\
\mbox{$q=\tau_g/T_2$} & \mbox{$2\times10^{-4}$} & \mbox{$10^{-5}$}\\
\mbox{$\Theta_c$} & \mbox{$5\times10^{3}$} & \mbox{$10^{5}$}\\
Photons per pulse \mbox{$N_{\rm ph}$} & \mbox{$6\times10^{4}$} & \mbox{$6\times10^{8}$}\\
\mbox{$q_{\rm drive}$} & \mbox{$1\times10^{-5}$} & \mbox{$1\times10^{-9}$}\\
Connectivity & square lattice & all-to-all\\
Unprotected size \mbox{$m$} & \mbox{$6\times10^{2}$} & \mbox{$(3$}--\mbox{$7)\times10^{4}$}\\
Cycle time \mbox{$\tau_{\rm cyc}$} & \mbox{$1~\mu$}s & \mbox{$10$}~ms\\
\mbox{$q_{\rm cyc}=\tau_{\rm cyc}/T_2$} & \mbox{$5\times10^{-3}$} & \mbox{$10^{-3}$}\\
\mbox{$P_{\rm diss}/N_{\rm phys}$} & \mbox{$1\times10^{-21}$}~W & \mbox{$3\times10^{-22}$}~W\\
\hline\hline
\end{tabular}
\end{table}

\emph{Superconducting transmons.} With \mbox{$\Theta_c\simeq5\times10^{3}$} and
nearest-neighbor gates on a square lattice, registration alone limits an
unprotected GHZ-type register to several hundred qubits, and by
Eq.~(\ref{eq:volume}) an unprotected computation to a space-time volume
\mbox{$ND_c\lesssim10^{3}$} for \mbox{$\epsilon_F=0.1$}. The contribution of the control
field, \mbox{$q_{\rm drive}\simeq1\times10^{-5}$}, is about five percent of the
intrinsic registration probability: small, but not negligible if \mbox{$T_2$}
improves by another order of magnitude at fixed pulse energy. The registration
probability per correction cycle lies only a factor of two below the
threshold, which makes the dephasing time, and not the size, the quantity
that controls the error-correction overhead through
Eq.~(\ref{eq:distance}).

\emph{Trapped ions.} The long dephasing time gives
\mbox{$\Theta_c\simeq10^{5}$}, and all-to-all connectivity removes the factor
\mbox{$m^{1/D}$}, so registration alone would allow unprotected GHZ-type registers
of tens of thousands of qubits. In practice other error channels intervene
long before this limit. The control field is irrelevant as a registration
channel, \mbox{$q_{\rm drive}\sim10^{-9}$}. The slower cycle leaves the
registration probability per cycle an order of magnitude below threshold.

On both platforms the Landauer floor of Eq.~(\ref{eq:Pdiss}) is of the order
of \mbox{$10^{-21}$}~W per physical qubit, more than ten orders of magnitude below
any realistic control or cooling power. A machine with \mbox{$10^{6}$}
physical qubits must dissipate at least \mbox{$10^{-15}$}~W to export the
registered entropy.

In summary, the registration balance draws the same line for engineered and
for natural systems. A system that cannot export the entropy registered by
its environments sustains indivisible dynamics only up to a correlation
number set by the intensive factor \mbox{$\Theta_c$}; this is the situation of a
macroscopic body and of a register without error correction. A machine that
continually exports that entropy is subject only to the intensive threshold
condition of Eq.~(\ref{eq:threshold}), with a footprint and a power demand
that grow quasi-linearly with the number of logical qubits.

\section{Discussion}
\label{sec:discussion}

\subsection{Role of the indivisible stochastic interpretation}

All the results above are statements of standard quantum theory, and they
can be read without any interpretive commitment. In the language of the
standard formalism, \mbox{$\bar L$} is a relative entropy of
coherence~\cite{baumgratz2014} in a fixed basis, and \mbox{$\bar\delta$} measures the
failure of the Chapman-Kolmogorov composition law for the diagonal elements
of the density matrix in that basis. What the indivisible stochastic
interpretation~\cite{barandes2025,barandes2025indiv} contributes is the reason
for asking these questions and the meaning of the answers.

First, it singles out the basis. If physical reality consists of
configurations, the configuration basis is not a choice of the observer, and
the dephasing map \mbox{$\mathcal{D}_S$} acquires a definite physical meaning: it
is what a complete record of the configuration does to the density matrix.
The decomposition of Sec.~\ref{sec:decomposition} then separates the
configuration information into what the environment has registered, what the
transition probabilities reveal, and what remains hidden, and only the last is
tied to indivisibility. Second, it supplies an observer-independent criterion of classicality. A
process is classical when its configuration dynamics is divisible, and
division events are associated with the recording of the configuration by an
environment~\cite{barandes2025,calvo2027}. Our registration rate quantifies this
association. Third, it assigns the wave function a role that fits the
balance naturally. The wave function is not the system but a record of how
much configuration information is currently hidden, and of how the hidden
information will shape the transition probabilities once the process is
completed. Together, these three elements turn the question of the
quantum-to-classical transition into a question about the flow of
configuration information.

Two cautions are in order. First, \mbox{$\bar\delta$} depends on the second
interval \mbox{$\mathcal{E}_2$} as well as on the first, and it is in general
only a lower bound on the probability that the configuration has not been
registered (Appendix~\ref{app:probabilistic_proof}). Second, none of our
results depends on whether the interpretation is affected by no-go theorems on
the status of the wave function~\cite{pusey2012}, a question addressed in
Refs.~\cite{barandes2025,barandes2025indiv}.

\subsection{Relation to other approaches}

\emph{Related work on indivisible stochastic processes.} Calvo has argued
that an environment with many more degrees of freedom than the system almost
always produces a division event, so that a macroscopic body, part of which
acts as an environment for the rest, behaves classically~\cite{calvo2027}.
Doukas has shown that recording the configuration removes the off-diagonal
elements of the density matrix without changing the configuration
probabilities, and that these elements carry predictive information that only
a subsequent continuation reveals~\cite{doukas2026}. The present work makes
both statements quantitative: the hidden information measures how far a
partial record falls short of a division event, Theorem~\ref{theorem:bound}
bounds the indivisibility that the remaining off-diagonal elements can
produce, and the registration balance describes how the record is completed
in time. It also qualifies the conclusion about macroscopic bodies: the
balance excludes indivisible processes whose correlation number grows with
size, not a macroscopic number of constituents that evolve indivisibly and
independently. At the level of the transition probabilities alone, the weaker
notion of divisibility of Sec.~\ref{sect:indiv_metrics} can be tested through
the monotonic decrease of
information~\cite{buscemi2016,pimenta2025,doukas2026}, and the classicality of
multi-time statistics has been tied to the generation and detection of
coherence~\cite{smirne2019,milz2020}. These criteria identify indivisibility
or non-classicality, but they do not bound it by the information hidden from
the environment, which is what Theorem~\ref{theorem:bound} provides.

\emph{Decoherence and einselection.} The qualitative conclusion is that of
decoherence theory~\cite{zurek2003}: the environment rapidly registers which
of several macroscopically distinct configurations is realized, whereas many
constituents that evolve independently are registered no faster than a
single one. The growth of the registration rate with the separation of the
configurations involved has been observed directly~\cite{brune1996}. The
present framework adds three elements: an exact balance between hiding and
registration in place of a decay rate alone; a single quantity, the
correlation number, whose growth with size identifies which processes are
fragile; and a quantitative link from the surviving hidden information to
the divisibility of the configuration process.

\emph{Quantum Darwinism and spectrum broadcast structures.} These approaches
characterize classical objectivity by the redundancy of the records that the
environment holds~\cite{zurek2009,horodecki2015}. They describe the records
once they exist; our balance describes the rate at which they form. The two
descriptions meet in the correlation number:
\mbox{$m_{\rm eff}-1=\bar T/\bar L$} is the redundancy with which each hidden
bit is exposed to local environments, and therefore the redundancy that its
record can reach. Churilov has given such redundancy a thermodynamic meaning,
through the excess work needed to erase a record cloud with controllers that
cannot act jointly on its fragments, and has defined from it a thermodynamic
record number~\cite{churilov2026}. When \mbox{$\sigma_k$} is of rank one and each
local environment records the configuration of its own site, this record
number, \mbox{$\sum_iH(J_i)/H(J)$}, coincides with the correlation number
(Sec.~\ref{sec:meff}). The correlation number thus predicts, before any record
exists, how redundant the records will be. Registration itself erases nothing;
in our setting erasure enters only through the ancilla reset of
Sec.~\ref{sec:qec}.

\emph{Coarse-grained measurements.} Classical dynamics also emerges when the
resolution of the measurements is restricted~\cite{kofler2007}. That
mechanism refers to the observer. The criterion used here, divisibility of
the configuration process, does not, and the two are complementary.

\emph{Objective collapse.} Collapse models modify the dynamics so that the
wave function localizes spontaneously, even in perfect isolation, once the
configurations it spans are sufficiently
distinct~\cite{ghirardi1986,diosi1989,penrose1996}. No modification is made
here, and the difference is testable in principle. In our case the size
limit scales with \mbox{$\Theta_c$}: it recedes as the registration rate \mbox{$\gamma_0$}
is reduced, and it disappears when the registered entropy is exported. A
collapse mechanism would leave a residual limit that neither isolation nor
error correction removes.

\emph{Error correction and objectivity.} Maity, Onggadinata and Koh have
shown that protecting logical quantum information and forming redundant
classical records of it exclude each other~\cite{maity2026}. In their model
each environment qubit couples to a logical operator of a Shor-code block, so
the environment registers the logical configuration directly; in our terms it
is a collective environment, against which the code offers no protection.
Section~\ref{sec:qec} describes the complementary case of local environments:
a code of distance \mbox{$d$} hides the logical configuration from every set of
fewer than \mbox{$d$} of them, so that no record of it can form, and protection
is paid for with entropy export, not with a limit on size.

\subsection{Experimental signatures}

The predictions are accessible with existing multi-qubit devices. For a
register of independent, locally dephased qubits, the indivisibility of a
GHZ Ramsey sequence should decay at the rate \mbox{$N\gamma_0$}, while the hidden
information of a product Ramsey sequence decays at the rate \mbox{$\gamma_0$} for
any \mbox{$N$} and its indivisibility remains appreciable for a time that grows
as \mbox{$\ln N/(2\gamma_0)$} (Sec.~\ref{sec:indiv}). A decay of the GHZ
indivisibility faster than \mbox{$N\gamma_0$} signals a collective environment.
Both behaviors have been observed in GHZ-type registers. In a chain of \mbox{$36$}
superconducting qubits, the GHZ interference signal decayed as
\mbox{$(1-e_p)^{Nt/T}$}, with \mbox{$e_p$} an effective error per qubit and drive cycle of
duration \mbox{$T$}, i.e., at a rate proportional to \mbox{$N$}~\cite{bao2024}. With
trapped ions the rate grew quadratically with \mbox{$N$}, which was traced to
magnetic-field fluctuations common to all ions~\cite{monz2011}, an
environment of exactly this collective kind.

More generally, as long as nothing has been registered, the correlation
number \mbox{$m_{\rm eff}$} can be obtained from the configuration statistics
alone and compared with the measured lifetime of the indivisibility.

\subsection{Limitations and open questions}

The dynamical results rest on the model of Sec.~\ref{sec:model}, and
Sec.~\ref{sec:scope} lists its assumptions. Four extensions seem most
important. (i) \emph{Collective environments.} An environment coupled to
many sites registers a collective variable, and the single-site map
\mbox{$\mathcal{D}_i$} must be replaced accordingly. A control field shared by many
qubits is of this kind, and it is the one place where a size-dependent
effect of the control fields could arise. (ii) \emph{Sites of large local
dimension.} For a field mode or a center-of-mass coordinate, the size
dependence resides in the dependence of the registration rate on the
separation of the hidden values, not in \mbox{$m_{\rm eff}$}. (iii)
\emph{Relaxation and memory.} Relaxation toward fewer configurations acts
as entropy export (Sec.~\ref{sec:scope}), so that a steady-state version of the
size limit is needed. Environments with memory, which make the evolution of the density
matrix non-Markovian, can return information, and then the loss rate can be
negative. (iv) \emph{The choice of
configurations.} For particles the configurations are positions, for fields
they are field amplitudes. The correlation number differs between the two
descriptions, and a general statement of their equivalence is lacking.

Two further points concern the measures themselves. The correlated hidden
information \mbox{$\bar T$} is not a measure of entanglement: it can be nonzero when the density matrix is separable,
although by Lemma~\ref{lem:separable} only once at least as much entropy has
been registered, and it vanishes for some entangled wave functions. And
while Eq.~(\ref{eq:main}) is a rigorous bound, the size limit of
Eq.~(\ref{eq:mcrit}) is an order-of-magnitude estimate: it uses the build
time \mbox{$\tau_{\rm build}\gtrsim m^{1/D}/\omega_{\perp}$}, which follows from the
speed limits only up to factors of order unity.

\section{Conclusions}
\label{sec:conclusions}

Working within the indivisible stochastic interpretation of quantum
mechanics, we have shown that indivisibility is bounded by the configuration
information hidden from the environment. Specifically, the configuration information of a process splits into
a registered, a visible, and a hidden part, and only the hidden part, whether
it concerns the current configuration or the transition that led to it, can
support indivisibility. The hidden information is generated by the
configuration-mixing terms of the Hamiltonian and registered by the
environment, at a rate that grows with the number of local environments to
which each hidden bit is exposed. As a result,
a system that sustains indivisible processes whose correlation number grows
with its size is itself limited in size. Therefore, a process that hides which of several
macroscopically distinct configurations is realized cannot be sustained. Conversely, a
macroscopic number of constituents that evolve indivisibly but independently
is not excluded. An error-corrected quantum computer escapes the limit by
exporting the registered entropy, at a cost that is extensive but negligible
in practice, so the registration balance leaves the road to large-scale
quantum computing open.

\begin{acknowledgments}
The author gratefully acknowledges the extensive consultation and collaborative assistance of both Google AI's Gemini 4 Hydrogen and Anthropic's Claude Opus 5.5 AI collaborators in the refinement, logical structuring, and layout formatting of this manuscript. 
\end{acknowledgments}

\appendix

\section{Relative entropy of a dephased density matrix}\label{appendix:Umegaki-to-von-Neumann}

\begin{lemma}
Let \mbox{$\{P_a\}$} be orthogonal projectors with \mbox{$\sum_aP_a=I$}, and let
\mbox{$\mathcal{D}[\rho]\equiv\sum_aP_a\,\rho\,P_a$}. For every density matrix
\mbox{$\rho$},
\begin{equation}
  D\left(\rho \;\Big\Vert\; \mathcal{D}[\rho]\right) = S\left(\mathcal{D}[\rho]\right) - S(\rho).
\end{equation}
For \mbox{$P_a=|a\rangle\langle a|$} this gives Eq.~(\ref{eq:path_leakage_gap});
for the single-site projectors \mbox{$P^{(i)}_a$} it gives Eq.~(\ref{eq:DCi}).
\end{lemma}

\begin{proof}
By definition~\cite{umegaki1962},
\[
D(\rho\parallel\sigma)=-S(\rho)-\text{Tr}(\rho\log_2\sigma).
\]
The density
matrix \mbox{$\mathcal{D}[\rho]$} is block diagonal with respect to the \mbox{$P_a$}, so it
commutes with every \mbox{$P_a$}, and so does its logarithm, taken on its support,
which contains the support of \mbox{$\rho$}. Hence
\[
\log_2\mathcal{D}[\rho]=\sum_aP_a\left(\log_2\mathcal{D}[\rho]\right)P_a,
\]
and
\begin{equation}
\begin{split}
\text{Tr}\left(\rho\log_2\mathcal{D}[\rho]\right)
&=\sum_a\text{Tr}\left(P_a\rho P_a\log_2\mathcal{D}[\rho]\right)\\
&=\text{Tr}\left(\mathcal{D}[\rho]\log_2\mathcal{D}[\rho]\right)
=-S\left(\mathcal{D}[\rho]\right).
\end{split}
\end{equation}
Substituting this into the definition gives the result.
\end{proof}

\section{Decomposition of the configuration information}
\label{app:decomposition}

\begin{lemma}\label{lem:decomposition}
Eq.~(\ref{eq:Cq_split}) holds, and the transition hidden information
\mbox{$I(K;S)-I(K;J)$} is non-negative.
\end{lemma}

\begin{proof}
By Eqs.~(\ref{eq:Smaxbar}) and (\ref{eq:Smax_marginal}) and the linearity of
\mbox{$\mathcal{D}_S$},
\[
I(K;J)=H(J)-H(J|K)=S_{\max}(\bar\sigma)-\bar S_{\max}
\]
is the Holevo information of the ensemble \mbox{$\{\mathcal{D}_S[\sigma_k]\}$}
with equal weights, just as \mbox{$I(K;S)=S(\bar\sigma)-\bar S$} is that of
\mbox{$\{\sigma_k\}$}. Since every hidden information is the difference between
a maximal and a registered entropy, Eqs.~(\ref{eq:path_leakage_gap}) and
(\ref{eq:Smax_split}),
\[
\begin{aligned}
\bar L-L(\bar\sigma)&=\big[\bar S_{\max}-\bar S\big]
-\big[S_{\max}(\bar\sigma)-S(\bar\sigma)\big]\\
&=I(K;S)-I(K;J),
\end{aligned}
\]
which is Eq.~(\ref{eq:Cq_split}).

The Holevo information of \mbox{$\{\sigma_k\}$} is the relative entropy
between the joint density matrix
\[
\rho_{KS}\equiv\frac{1}{d_S}\sum_{k=1}^{d_S}|k\rangle\langle k|\otimes\sigma_k
\]
and the product of its marginals. Applying \mbox{$\mathcal{D}_S$} to the
second factor turns it into that of \mbox{$\{\mathcal{D}_S[\sigma_k]\}$},
and the relative entropy does not increase under this
channel~\cite{nielsenchuang}. Hence \mbox{$I(K;S)-I(K;J)\geq0$}.
\end{proof}

\section{Range of the indivisibility and the probability of a division event}
\label{app:probabilistic_proof}

\begin{lemma}\label{lem:range}
For every initial configuration \mbox{$k$} and every \mbox{$\mathcal{E}_2$},
\begin{equation}
\delta(\sigma_k)\leq\left(\frac{d_S}{d_S-1}\right)\frac12
\left\|\sigma_k-\mathcal{D}_S[\sigma_k]\right\|_1\leq1 .
\label{eq:app_range}
\end{equation}
\end{lemma}

\begin{proof}
By Eqs.~(\ref{eq:Gamma_t0}), (\ref{eq:Gammas}) and (\ref{eq:chapman}), the two distributions
compared in Eq.~(\ref{eq:delta_k_def}) are the diagonals of
\mbox{$\mathcal{E}_2[\sigma_k]$} and \mbox{$\mathcal{E}_2[\mathcal{D}_S[\sigma_k]]$}. The
total-variation distance between the diagonals of two density matrices does
not exceed their trace distance, and a channel does not increase the trace
distance~\cite{nielsenchuang}; this gives the first inequality. For the
second, write the dephasing map as a uniform mixture of unitaries,
\mbox{$\mathcal{D}_S[\rho]=d_S^{-1}\sum_{n=0}^{d_S-1}Z^n\rho Z^{-n}$} with
\mbox{$Z=\sum_je^{2\pi ij/d_S}|j\rangle\langle j|$}, so that
\[
\rho-\mathcal{D}_S[\rho]=\frac{1}{d_S}\sum_{n=1}^{d_S-1}\left(\rho-Z^n\rho Z^{-n}\right).
\]
Each of the \mbox{$d_S-1$} terms is a difference of two density matrices,
whose trace distance is at most one, and the triangle inequality gives
\[
\tfrac12\|\rho-\mathcal{D}_S[\rho]\|_1\leq\frac{d_S-1}{d_S}
\]
for every density matrix \mbox{$\rho$}.
\end{proof}

We now show that \mbox{$\delta(\sigma_k)$} is a lower bound on the probability that no
division event has occurred by time \mbox{$t$}, in a picture in which the
environment either registers the configuration completely at time \mbox{$t$} or not
at all. Let \mbox{$\sigma^{\rm iso}_k$} be the density matrix that the system would
have at time \mbox{$t$} without registration. With probability \mbox{$P_{\rm div}$} the
configuration is completely registered, which replaces \mbox{$\sigma^{\rm iso}_k$}
by \mbox{$\mathcal{D}_S[\sigma^{\rm iso}_k]$}; otherwise it is left untouched. The
density matrix at time \mbox{$t$} is then
\begin{equation}
\sigma_k=P_{\rm surv}\,\sigma^{\rm iso}_k
+\left(1-P_{\rm surv}\right)\mathcal{D}_S[\sigma^{\rm iso}_k],
\label{eq:app_prob_decomposition}
\end{equation}
with \mbox{$P_{\rm surv}\equiv1-P_{\rm div}$}. The Ramsey sequences of
Sec.~\ref{sec:ramsey} are of this form, with \mbox{$P_{\rm surv}=1-p$}.

\begin{lemma}
\mbox{$\delta(\sigma_k)\leq P_{\text{surv}}$}.
\end{lemma}

\begin{proof}
Since \mbox{$\mathcal{D}_S$} is idempotent,
\mbox{$\mathcal{D}_S[\sigma_k]=\mathcal{D}_S[\sigma^{\rm iso}_k]$}, and
Eq.~(\ref{eq:app_prob_decomposition}) gives
\mbox{$\sigma_k-\mathcal{D}_S[\sigma_k]
=P_{\rm surv}\left(\sigma^{\rm iso}_k-\mathcal{D}_S[\sigma^{\rm iso}_k]\right)$}.
By Eqs.~(\ref{eq:Gamma_t0}), (\ref{eq:Gammas}) and (\ref{eq:chapman}) and the linearity of
\mbox{$\mathcal{E}_2$}, every difference between the actual and the divisible
transition probabilities is multiplied by \mbox{$P_{\rm surv}$},
\begin{equation}\label{eq:app_subtract_prob}
\begin{split}
&(\Gamma(t', 0))_{ik} - (\Gamma_{\text{div}}(t', 0))_{ik} \\
&=P_{\text{surv}}\,\langle i|\mathcal{E}_2\big[\sigma^{\rm iso}_k-\mathcal{D}_S[\sigma^{\rm iso}_k]\big]|i\rangle .
\end{split}
\end{equation}
Hence \mbox{$\delta(\sigma_k)=P_{\rm surv}\,\delta(\sigma^{\rm iso}_k)$}, where
\mbox{$\delta(\sigma^{\rm iso}_k)$} is the indivisibility that the same \mbox{$\mathcal{E}_2$}
would produce from \mbox{$\sigma^{\rm iso}_k$}. By Lemma~\ref{lem:range},
\mbox{$\delta(\sigma^{\rm iso}_k)\leq1$}, so that
\begin{equation}\label{eq:app_final_cancellation}
\delta(\sigma_k) \leq P_{\text{surv}}.
\end{equation}
\end{proof}

Equality holds when \mbox{$\sigma^{\rm iso}_k$} and \mbox{$\mathcal{E}_2$} saturate
Lemma~\ref{lem:range}, as in the Ramsey sequences, for which
\mbox{$\delta(\sigma_k)=1-p$} [Eq.~(\ref{eq:Delta_ramsey})].

\section{Lindblad form of local registration}
\label{app:lindblad}

Let \mbox{$P^{(i)}_a$} be the projector of site \mbox{$i$} onto the value
\mbox{$a$}, as in Eq.~(\ref{eq:Di}), let \mbox{$\omega\equiv e^{2\pi i/d_0}$},
and let \mbox{$Z_i\equiv\sum_{a=1}^{d_0}\omega^{a}P^{(i)}_a$}, a unitary that acts
on site \mbox{$i$} alone. Its powers are
\mbox{$Z_i^{\,n}=\sum_a\omega^{na}P^{(i)}_a$}, so that
\[
Z_i^{\,n}\sigma Z_i^{-n}=\sum_{a,b=1}^{d_0}\omega^{n(a-b)}\,P^{(i)}_a\,\sigma\,P^{(i)}_b .
\]
Averaging over \mbox{$n=0,\dots,d_0-1$} removes every block with
\mbox{$a\neq b$}, because
\[
\frac{1}{d_0}\sum_{n=0}^{d_0-1}\omega^{n(a-b)}=\delta_{ab}
\]
for \mbox{$a,b\in\{1,\dots,d_0\}$}. By Eq.~(\ref{eq:Di}), therefore,
\begin{equation}
\mathcal{D}_i[\sigma]=\frac{1}{d_0}\sum_{n=0}^{d_0-1}Z_i^{\,n}\,\sigma\,Z_i^{-n}:
\label{eq:Di_unitary}
\end{equation}
the single-site dephasing map is a uniform mixture of \mbox{$d_0$} unitaries.
The term \mbox{$n=0$} is \mbox{$\sigma$} itself, so that the dissipator of
Eq.~(\ref{eq:master}) becomes
\[
\gamma_0\left(\mathcal{D}_i[\sigma]-\sigma\right)
=\frac{\gamma_0}{d_0}\sum_{n=1}^{d_0-1}\left(Z_i^{\,n}\sigma Z_i^{-n}-\sigma\right).
\]
With the jump operators \mbox{$L_{i,n}\equiv\sqrt{\gamma_0/d_0}\,Z_i^{\,n}$},
for which \mbox{$L_{i,n}^\dagger L_{i,n}=(\gamma_0/d_0)I$} because
\mbox{$Z_i$} is unitary, each term takes the Lindblad
form~\cite{lindblad1976,gorini1976},
\[
\frac{\gamma_0}{d_0}\left(Z_i^{\,n}\sigma Z_i^{-n}-\sigma\right)
=L_{i,n}\,\sigma\,L_{i,n}^\dagger
-\tfrac12\left\{L_{i,n}^\dagger L_{i,n},\sigma\right\}.
\]
The jump operators are diagonal in the configuration basis, so the generator
leaves the configuration probabilities unchanged, as assumption (ii) of
Sec.~\ref{sec:model} requires. For qubits, \mbox{$d_0=2$}, there is a single
jump operator per site, \mbox{$Z_i$} is the Pauli matrix \mbox{$Z$} up to a sign,
and the dissipator reduces to
\mbox{$(\gamma_0/2)\sum_i\left(Z_i\sigma Z_i-\sigma\right)$}.

\section{Local hidden information}
\label{app:local}

This appendix proves the bounds on the local hidden information of
Sec.~\ref{sec:meff} and its relation to separability.

\begin{lemma}
\label{lem:DCi}
For every density matrix \mbox{$\sigma_k$} and for every site \mbox{$i$},
\begin{equation}
\begin{aligned}
&0\leq L_i(\sigma_k)\leq
\min\!\left(\log_2 d_0,\;L(\sigma_k)\right),\\
&L(\sigma_k)\leq\sum_{i=1}^{N}L_i(\sigma_k) .
\end{aligned}
\label{eq:DCibounds}
\end{equation}
\end{lemma}

\begin{proof}
Dephasing does not decrease entropy, and
\mbox{$\mathcal{D}_S[\sigma_k]$} is obtained from \mbox{$\mathcal{D}_i[\sigma_k]$} by
dephasing the remaining sites, so
\mbox{$S(\sigma_k)\leq S(\mathcal{D}_i[\sigma_k])\leq S(\mathcal{D}_S[\sigma_k])$}.
This gives \mbox{$0\leq L_i(\sigma_k)\leq L(\sigma_k)$}. Next,
\mbox{$\mathcal{D}_i$} is a uniform mixture of \mbox{$d_0$} unitaries,
Eq.~(\ref{eq:Di_unitary}), and the entropy of a mixture
exceeds the average entropy by at most the Shannon entropy of the
weights~\cite{nielsenchuang}; hence \mbox{$L_i(\sigma_k)\leq\log_2 d_0$}. Finally,
write \mbox{$\mathcal{D}_{<i}\equiv\mathcal{D}_1\circ\cdots\circ\mathcal{D}_{i-1}$}.
Telescoping the entropy difference gives
\begin{equation}
\begin{aligned}
L(\sigma_k)&=\sum_{i=1}^{N}
D\!\left(\mathcal{D}_{<i}[\sigma_k]\,\middle\|\,
\mathcal{D}_i\mathcal{D}_{<i}[\sigma_k]\right)\\
&\leq\sum_{i=1}^{N}
D\!\left(\sigma_k\,\middle\|\,\mathcal{D}_i[\sigma_k]\right),
\end{aligned}
\end{equation}
where the inequality is the monotonicity of the relative entropy under the
channel \mbox{$\mathcal{D}_{<i}$}, which commutes with \mbox{$\mathcal{D}_i$}.
\end{proof}

Let \mbox{$J=(J_1,\dots,J_N)$} be distributed according to the configuration
probabilities \mbox{$p^{(k)}$} of \mbox{$\sigma_k$}, let \mbox{$J_{\neg i}$}
denote all components of \mbox{$J$} except the \mbox{$i$}-th, and let
\mbox{$\sigma_{k,\neg i}$} be the reduced density matrix of all sites except
site \mbox{$i$}. With the conditional entropy of site \mbox{$i$} given the
remaining sites and the entropy of the configuration of site \mbox{$i$}
conditioned on the remaining sites,
\[
\begin{aligned}
S(i|\neg i)&\equiv S(\sigma_k)-S(\sigma_{k,\neg i}),\\
H(J_i|\neg i)&\equiv S(\mathcal{D}_i[\sigma_k])-S(\sigma_{k,\neg i}),
\end{aligned}
\]
Eq.~(\ref{eq:DCi}) gives, by adding and subtracting
\mbox{$S(\sigma_{k,\neg i})$},
\begin{equation}
L_i(\sigma_k)=H\!\left(J_i\,\middle|\,\neg i\right)
-S\!\left(i\,\middle|\,\neg i\right)
\label{eq:DCidentity}
\end{equation}
for every \mbox{$\sigma_k$} and every site \mbox{$i$}. This is a known identity
between the entropy of a measured observable conditioned on a quantum memory
and the relative entropy of the dephased density matrix~\cite{coles2017}.

\begin{lemma}[Separable density matrices]
\label{lem:separable}
If \mbox{$\sigma_k$} is separable across every cut between one site and the
remaining sites, in particular if it is fully separable, then
\begin{equation}
\sum_{i=1}^{N}L_i(\sigma_k)\leq S_{\max}(\sigma_k),
\qquad\text{i.e.,}\qquad
T(\sigma_k)\leq S(\sigma_k).
\label{eq:sepsum}
\end{equation}
\end{lemma}

\begin{proof}
If \mbox{$\sigma_k$} is separable across the cut between site \mbox{$i$} and the
remaining sites, the conditional entropy is non-negative,
\mbox{$S(i|\neg i)\geq0$}~\cite{horodecki1996,cerf1997,nielsen2001}, and
Eq.~(\ref{eq:DCidentity}) gives
\begin{equation}
L_i(\sigma_k)\leq H\!\left(J_i\,\middle|\,\neg i\right)
\leq H\!\left(J_i\,\middle|\,J_{\neg i}\right).
\label{eq:sepsite}
\end{equation}
The second inequality holds for every \mbox{$\sigma_k$}: dephasing the remaining
sites is a channel acting on the conditioning system, which cannot decrease a
conditional entropy, and after it the conditional entropy is
\mbox{$H(J)-H(J_{\neg i})=H(J_i|J_{\neg i})$}. Summing over \mbox{$i$} and using
the chain rule,
\begin{equation}
\sum_{i=1}^{N}H(J_i|J_{\neg i})
\leq\sum_{i=1}^{N}H(J_i|J_1,\dots,J_{i-1})=H(J),
\end{equation}
and \mbox{$H(J)=S(\mathcal{D}_S[\sigma_k])=S_{\max}(\sigma_k)$}. Finally,
\[
T(\sigma_k)=\sum_iL_i(\sigma_k)-S_{\max}(\sigma_k)+S(\sigma_k)
\leq S(\sigma_k).
\]
\end{proof}

By Eq.~(\ref{eq:DCidentity}), local hidden information in excess of
\mbox{$H(J_i|\neg i)$} is the same thing as a negative conditional entropy.
Lemma~\ref{lem:separable} is the entropic separability
criterion~\cite{horodecki1996,cerf1997,nielsen2001} written in terms of
configurations. Because Eq.~(\ref{eq:sepsum}) uses the configuration
probabilities alone, it is weaker than the criterion from which it derives: each site of a
cluster wave function has a negative conditional entropy, although
\mbox{$\bar T=0$}.

\section{Registration and fidelity}
\label{app:fidelity}

Let \mbox{$|\psi_k(t)\rangle$} be the wave function that the Hamiltonian alone
produces from \mbox{$|k\rangle$}, and let \mbox{$\sigma_k(t)$} evolve under
Eq.~(\ref{eq:master}). We compare the two at time \mbox{$\tau$} through the
fidelity
\mbox{$F_k\equiv\langle\psi_k(\tau)|\sigma_k(\tau)|\psi_k(\tau)\rangle$} and its
average \mbox{$\bar F\equiv d_S^{-1}\sum_kF_k$}.

To first order in \mbox{$\gamma_0\tau$}, at most one registration event occurs,
and the events at different times and sites contribute additively. In the
interval \mbox{$dt$} around \mbox{$t$}, the environment of site \mbox{$i$}
replaces \mbox{$|\psi_k(t)\rangle\langle\psi_k(t)|$} by
\mbox{$\mathcal{D}_i\big[|\psi_k(t)\rangle\langle\psi_k(t)|\big]$} with
probability \mbox{$\gamma_0dt$} (Sec.~\ref{sec:model}). The subsequent unitary
evolution maps \mbox{$|\psi_k(t)\rangle$} to \mbox{$|\psi_k(\tau)\rangle$} and
preserves overlaps, so the fidelity lost in this event is
\[
\begin{aligned}
&1-\big\langle\psi_k(t)\big|\,\mathcal{D}_i\big[|\psi_k(t)\rangle\langle\psi_k(t)|\big]\,\big|\psi_k(t)\big\rangle\\
&\qquad=1-\sum_a\big(p^{(k)}_i(a,t)\big)^2 ,
\end{aligned}
\]
where
\mbox{$p^{(k)}_i(a,t)\equiv\langle\psi_k(t)|P^{(i)}_a|\psi_k(t)\rangle$}, with
\mbox{$P^{(i)}_a$} the projector of site \mbox{$i$} onto the value \mbox{$a$}
(Sec.~\ref{sec:model}), is the marginal configuration distribution of site
\mbox{$i$}. Summing over sites and
times,
\begin{equation}
1-F_k=\gamma_0\int_0^{\tau}\sum_{i=1}^{N}
\Big[1-\sum_a\big(p^{(k)}_i(a,t)\big)^{2}\Big]dt .
\label{eq:fidelity}
\end{equation}

The bracket is the linear entropy of the site marginal. Since
\mbox{$\ln x\leq x-1$}, \mbox{$-\ln p\geq1-p$} for every probability
\mbox{$p$}, so that
\[
1-\sum_ap_a^2=\sum_ap_a(1-p_a)\leq-\sum_ap_a\ln p_a=(\ln2)\,H(p),
\]
with equality, up to the replacement of \mbox{$\ln2$} by \mbox{$1/2$}, for a
uniform distribution over two values. To first order, \mbox{$\sigma_k(t)$} may
be replaced by \mbox{$|\psi_k(t)\rangle\langle\psi_k(t)|$} in the integrand, and
for this rank-one density matrix
\mbox{$L_i=H\big(p^{(k)}_i\big)$} (Sec.~\ref{sec:meff}). Hence
\mbox{$1-F_k\leq(\ln2)\,\gamma_0\int_0^{\tau}\sum_iL_i(\sigma_k(t))\,dt$}, and
averaging over \mbox{$k$},
\begin{equation}
1-\bar F\leq(\ln2)\,\gamma_0\int_0^{\tau}\sum_{i=1}^{N}\bar L_i\,dt .
\label{eq:fidelity_bound}
\end{equation}
For qubits with uniform site marginals, the inequality becomes an equality
with \mbox{$\ln2$} replaced by \mbox{$1/2$}.

The integral on the right-hand side is the one bounded in
Eq.~(\ref{eq:Cqbound}), since \mbox{$\sum_i\bar L_i=m_{\rm eff}\bar L$}. If at
most a fraction \mbox{$\epsilon$} of the hidden information is registered,
\mbox{$\bar L^{(\tau)}\geq(1-\epsilon)\,\bar S^{(\tau)}_{\max}$}, then
\mbox{$\gamma_0\int_0^{\tau}\sum_i\bar L_i\,dt\leq\epsilon\,\bar S^{(\tau)}_{\max}$},
and Eq.~(\ref{eq:fidelity_bound}) gives Eq.~(\ref{eq:fidelityeps}).

\section{Environments that preserve diagonality}
\label{app:relax}

\begin{lemma}\label{lem:relax}
Let
\[
\frac{d\sigma}{dt}=-\frac{i}{\hbar}[H,\sigma]+\sum_\alpha\mathcal{L}_\alpha[\sigma],
\]
where every \mbox{$\mathcal{L}_\alpha$} generates a semigroup
\mbox{$e^{s\mathcal{L}_\alpha}$}, \mbox{$s\geq0$}, that maps diagonal density
matrices to diagonal density matrices. Then, wherever the derivatives exist,
\begin{equation}
\begin{aligned}
&\frac{dL(\sigma)}{dt}=R_{\rm hide}-\sum_\alpha R_\alpha,\\
&R_\alpha\equiv-\frac{d}{ds}L\!\left(e^{s\mathcal{L}_\alpha}\sigma\right)\Big|_{s=0}\geq0,
\end{aligned}
\label{eq:app_relax}
\end{equation}
where \mbox{$R_{\rm hide}$} is the contribution of the Hamiltonian to
\mbox{$dS_{\max}(\sigma)/dt$}, Eq.~(\ref{eq:Rhide}). For the local dephasing of
Eq.~(\ref{eq:master}), \mbox{$R_\alpha$} equals the registration rate of
Proposition~\ref{thm:reg}.
\end{lemma}

\begin{proof}
For a trace-preserving evolution,
\[
\frac{dL(\sigma)}{dt}={\rm Tr}\left(\dot\sigma\log_2\sigma\right)
-{\rm Tr}\left(\mathcal{D}_S[\dot\sigma]\log_2\mathcal{D}_S[\sigma]\right),
\]
which is linear in \mbox{$\dot\sigma$}, so that the contributions of the
Hamiltonian and of the individual generators add. In the Hamiltonian term the
first trace vanishes, because unitary evolution preserves \mbox{$S(\sigma)$}, and
the second gives \mbox{$R_{\rm hide}$}. The term of \mbox{$\mathcal{L}_\alpha$} is
\mbox{$-R_\alpha$}. To show \mbox{$R_\alpha\geq0$}, note that for every diagonal
density matrix \mbox{$\tau$},
\mbox{$D(\rho\,\|\,\tau)=D(\rho\,\|\,\mathcal{D}_S[\rho])+D(\mathcal{D}_S[\rho]\,\|\,\tau)$},
because \mbox{$\log_2\tau$} is diagonal; hence \mbox{$L(\rho)$} is the minimum of
\mbox{$D(\rho\,\|\,\tau)$} over diagonal \mbox{$\tau$}. With
\mbox{$\Phi_s\equiv e^{s\mathcal{L}_\alpha}$}, the density matrix
\mbox{$\Phi_s[\mathcal{D}_S[\sigma]]$} is diagonal, and the monotonicity of the
relative entropy under channels gives
\[
L(\Phi_s[\sigma])\leq D\!\left(\Phi_s[\sigma]\,\middle\|\,\Phi_s[\mathcal{D}_S[\sigma]]\right)
\leq D\!\left(\sigma\,\middle\|\,\mathcal{D}_S[\sigma]\right)=L(\sigma)
\]
for all \mbox{$s\geq0$}, so that the derivative at \mbox{$s=0$} is not positive.
Finally, local dephasing leaves \mbox{$\mathcal{D}_S[\sigma]$} unchanged, since
\mbox{$\mathcal{D}_S\circ\mathcal{D}_i=\mathcal{D}_S$}, so its term is
\mbox{$-dS(\sigma)/dt$}, the negative of the registration rate of
Proposition~\ref{thm:reg}.
\end{proof}

\section{Photon number per control pulse}
\label{app:platforms}

Table~\ref{tab:platforms} uses the number of photons \mbox{$N_{\rm ph}$} in a
resonant \mbox{$\pi$} pulse of duration \mbox{$\tau_\pi$} to evaluate the control-field
term of Eq.~(\ref{eq:qdrive}). Here we estimate \mbox{$N_{\rm ph}$} for the two
platforms of the table. The pulse duration \mbox{$\tau_\pi$} of a single-qubit
rotation need not equal the duration \mbox{$\tau_g$} of an entangling gate.

\emph{Superconducting transmons.} A transmon is driven through a transmission line to which it is weakly
coupled. If \mbox{$\gamma_d$} is the rate at which the qubit relaxes radiatively
into the drive line and \mbox{$\Phi$} is the photon flux of the incoming pulse,
input-output theory gives the Rabi frequency
\mbox{$\Omega_R=2\sqrt{\gamma_d\Phi}$}~\cite{gardiner1985,walls2008}. A square
\mbox{$\pi$} pulse, \mbox{$\Omega_R\tau_\pi=\pi$}, therefore contains
\begin{equation}
N_{\rm ph}=\Phi\,\tau_\pi=\frac{\pi^{2}}{4\,\gamma_d\,\tau_\pi}
\label{eq:Nph_sc}
\end{equation}
photons. The coupling to the drive line is kept weak so that it does not
limit the lifetime of the qubit; we take \mbox{$1/\gamma_d=1$}~ms. For
\mbox{$\tau_\pi=40$}~ns this gives \mbox{$N_{\rm ph}\simeq6\times10^{4}$}.

\emph{Microwave-driven trapped ions.} A hyperfine qubit of a trapped ion, such as \mbox{$^{171}$}Yb\mbox{$^{+}$} with a
splitting of \mbox{$\nu_{\rm field}\simeq12.64$}~GHz, can be driven by the
near field of a microwave current in an integrated
electrode~\cite{wineland1998,leibfried2003}. We model the electrode as a
loop of radius \mbox{$R$} fed by a line of impedance \mbox{$Z_0$}. A peak current \mbox{$I$}
produces the field \mbox{$B=\mu_0I/2R$} at the center of the loop, and the Rabi
frequency of the magnetic dipole transition is \mbox{$\Omega=\gamma_eB$}, with
\mbox{$\gamma_e\simeq1.76\times10^{11}$}~rad\,s\mbox{$^{-1}$}T\mbox{$^{-1}$} the electron
gyromagnetic ratio. The current needed is \mbox{$I=2R\Omega/(\gamma_e\mu_0)$}, and
the average power delivered to the line is \mbox{$P=\tfrac12Z_0I^{2}$}. With
\mbox{$\Omega\tau_\pi=\pi$}, the energy of the pulse and its photon number are
\begin{equation}
E_{\rm pulse}=P\,\tau_\pi
=\frac{2\pi^{2}Z_0R^{2}}{\gamma_e^{2}\mu_0^{2}\,\tau_\pi},
\qquad
N_{\rm ph}=\frac{E_{\rm pulse}}{h\nu_{\rm field}} .
\label{eq:Nph_ion}
\end{equation}
For \mbox{$R=5~\mu$}m, \mbox{$Z_0=50~\Omega$} and \mbox{$\tau_\pi=100$}~\mbox{$\mu$}s this gives
\mbox{$E_{\rm pulse}\simeq5.0\times10^{-15}$}~J and
\mbox{$N_{\rm ph}\simeq6\times10^{8}$}.

\bibliography{references}

\end{document}